\documentclass[onecolumn,12pt]{IEEEtran}
\usepackage{setspace}
\IEEEoverridecommandlockouts
\usepackage{cite}
\usepackage{amsmath,amssymb,amsfonts}
\usepackage{algorithm}
\usepackage{algorithmic}

\usepackage{graphicx}
\usepackage{subcaption}
\usepackage{textcomp}
\usepackage{xcolor}
\usepackage{gensymb}
\usepackage{soul}
\usepackage{acro}
\usepackage{preamble}
\hypersetup{
  colorlinks=true, linkcolor=blue, citecolor=blue, urlcolor=black,
  pdftitle={Underwater Acoustic Reconfigurable Intelligent Surfaces: Practical Modeling, Operating Ranges, and Optimization---A Tutorial},
  pdfauthor={Robert Antwi, Omar Maraqa, Ahmed A. Al-Habob, Sylvester Aboagye, Octavia A. Dobre},
  pdfsubject={IEEE Internet of Things Journal;2026;13;19;10.1109/JIOT.2026.3716543},
  pdfkeywords={Internet of Underwater Things, underwater acoustic reconfigurable intelligent surface, underwater acoustic communication, data rate, secrecy rate}
}

\sethlcolor{lime}
\def\BibTeX{{\rm B\kern-.05em{\sc i\kern-.025em b}\kern-.08em
    T\kern-.1667em\lower.7ex\hbox{E}\kern-.125emX}}

\DeclareAcronym{uaris}{
  short = UARIS,
  long  = underwater acoustic reconfigurable intelligent surface
}

\DeclareAcronym{uac}{
  short = UAC,
  long  = underwater acoustic communication
}

\DeclareAcronym{iout}{
  short = IoUT,
  long  = Internet of Underwater Things
}

\DeclareAcronym{pso}{
  short = PSO,
  long  = particle swarm optimization
}

\DeclareAcronym{rlc}{
  short = RLC,
  long  = resistor-inductor-capacitor
}

\DeclareAcronym{lc}{
  short = LC,
  long  = inductor-capacitor
}

\DeclareAcronym{sc}{
  short = SC,
  long  = single-carrier
}

\DeclareAcronym{mc}{
  short = MC,
  long  = multi-carrier
}

\DeclareAcronym{snr}{
  short = SNR,
  long  = signal-to-noise ratio
}

\DeclareAcronym{em}{
  short = EM,
  long  = electromagnetic
}
\DeclareAcronym{ris}{
  short = RIS,
  long  = reconfigurable intelligent surface
}
\DeclareAcronym{auv}{
  short = AUV,
  long  = autonomous underwater vehicle
}
\DeclareAcronym{ofdm}{
  short = OFDM,
  long  = orthogonal frequency-division multiplexing
}
\DeclareAcronym{tx}{
  short = Tx,
  long  = transmitter
}
\DeclareAcronym{rx}{
  short = Rx,
  long  = receiver
}
\DeclareAcronym{upa}{
  short = UPA,
  long  = uniform planar array
}
\DeclareAcronym{csi}{
  short = CSI,
  long  = channel state information
}
\DeclareAcronym{nmse}{
  short = NMSE,
  long  = normalized mean-square error
}
\DeclareAcronym{mimo}{
  short = MIMO,
  long  = multiple-input multiple-output
}
\DeclareAcronym{los}{
  short = LoS,
  long  = line-of-sight
}
\DeclareAcronym{star}{
  short = STAR,
  long  = simultaneously transmitting and reflecting
}
\DeclareAcronym{isac}{
  short = ISAC,
  long  = integrated sensing and communication
}
\DeclareAcronym{mac}{
  short = MAC,
  long  = medium access control
}
\DeclareAcronym{otfs}{
  short = OTFS,
  long  = orthogonal time-frequency space
}
\DeclareAcronym{pwm}{
  short = PWM,
  long  = pulse-width modulation
}
\DeclareAcronym{fxlms}{
  short = FxLMS,
  long  = filtered-x least mean squares
}
\DeclareAcronym{dc}{
  short = DC,
  long  = direct current
}

\defvar{M}{Number of UARIS rows}
\defvar{N}{Number of UARIS columns}
\defvar{m, n}{Indices of the $(m,n)$-th UARIS element}
\defvar{K}{Number of subcarriers}
\defvar{k}{Subcarrier index}
\defvar{i}{PSO particle index}
\defvar{\ell}{Summation index in $H_1$ and $J_1$ series}
\defvar{\iota}{PSO iteration index}

\defvar{B}{Total available bandwidth}
\defvar{f_c}{Center frequency}
\defvar{f_k}{Center frequency of the $k$-th subcarrier}
\defvar{\Delta f}{Sub-bandwidth per subcarrier ($B/K$)}
\defvar{\omega}{Angular frequency (SC)}
\defvar{\omega_k}{Angular frequency of the $k$-th subcarrier ($2\pi f_k$)}
\defvar{\beta}{Acoustic wavenumber ($\omega / c_w$)}
\defvar{\beta_k}{Acoustic wavenumber at the $k$-th subcarrier ($\omega_k / c_w$)}

\defvar{z_{\text{var}}}{Variable impedance of a UARIS element ($z_{\text{var}}^{m,n}$ when element index is needed)}
\defvar{z_{\text{Total}}}{Total impedance of the equivalent circuit}
\defvar{R}{Fixed resistance of $z_{\text{var}}$}
\defvar{L_{\text{var}}}{Variable inductance (imaginary part of $z_{\text{var}}$)}
\defvar{L_{\text{var}}^{0}}{Resonant inductance}
\defvar{z_{\text{var}}^{0}}{Resonant impedance}
\defvar{z_{\text{var}}^{\min}}{Lower bound of the physical impedance range}
\defvar{z_{\text{var}}^{\max}}{Upper bound of the physical impedance range}
\defvar{z_{\text{var}}^{\text{low}}}{Lower bound of the feasible range $\mathcal{F}$}
\defvar{z_{\text{var}}^{\text{up}}}{Upper bound of the feasible range $\mathcal{F}$}
\defvar{\mathbf{Z}_{\text{var}}}{Impedance matrix}
\defvar{\mathbf{Z}_{\text{var}}^{\star}}{Optimized impedance matrix}
\defvar{\Gamma_\alpha}{Reflection coefficient of a UARIS element}
\defvar{\alpha}{Amplification factor}

\defvar{M_{\text{Head}}}{Head mass of the Tonpilz transducer}
\defvar{M_{\text{Tail}}}{Tail mass of the Tonpilz transducer}
\defvar{M_r}{Radiation reactance}
\defvar{R_r}{Radiation resistance}
\defvar{M_{\text{eq}}}{Equivalent mass (parallel combination of secondary-side masses)}
\defvar{C_n^E}{Mechanical compliance of the piezoelectric rings}
\defvar{C_0}{Capacitance of the piezoelectric rings}
\defvar{N_{\text{em}}}{Electromechanical turns ratio}
\defvar{D_a}{Diffraction constant}
\defvar{\rho_w}{Density of seawater}
\defvar{c_w}{Speed of sound in water}
\defvar{A_p}{Piston area}
\defvar{a_p}{Piston radius}
\defvar{u}{Velocity of the head mass}

\defvar{h_{d,r,k}}{Direct channel coefficient to the legitimate receiver ($k$-th subcarrier)}
\defvar{h_{d,e,k}}{Direct channel coefficient to the eavesdropper ($k$-th subcarrier)}
\defvar{h_{t,u,k}^{m,n}}{Channel from transmitter to $(m,n)$-th UARIS element ($k$-th subcarrier)}
\defvar{h_{u,r,k}^{m,n}}{Channel from $(m,n)$-th element to receiver ($k$-th subcarrier)}
\defvar{h_{u,e,k}^{m,n}}{Channel from $(m,n)$-th element to eavesdropper ($k$-th subcarrier)}
\defvar{\hat{h}_{d,e,k}}{Estimate of $h_{d,e,k}$ at the UARIS controller}
\defvar{\hat{h}_{u,e,k}^{m,n}}{Estimate of $h_{u,e,k}^{m,n}$ at the UARIS controller}
\defvar{\tilde{e}_{d,e,k}}{Direct-link eavesdropper CSI error ($k$-th subcarrier)}
\defvar{\tilde{e}_{u,e,k}^{m,n}}{UARIS-to-eavesdropper CSI error ($k$-th subcarrier)}
\defvar{\delta}{Eavesdropper CSI uncertainty level}
\defvar{r_{t,u}}{Transmitter-to-UARIS distance}
\defvar{r_{u,r}}{UARIS-to-receiver distance}
\defvar{r_{u,e}}{UARIS-to-eavesdropper distance}
\defvar{\theta_{\text{inc}}}{Incidence angle at the UARIS}
\defvar{\theta_{\text{ref}}}{Reflection angle from the UARIS}
\defvar{\phi_{t}^{m,n}}{Propagation phase from transmitter to $(m,n)$-th element}
\defvar{\phi_{u,r}^{m,n}}{Propagation phase from $(m,n)$-th element to receiver}

\defvar{\mu}{Transmit power fraction ($P_t / P_{\text{Total}}$)}
\defvar{p_{t,k}}{Transmit power on the $k$-th subcarrier}
\defvar{\sigma_u^2}{Noise variance at the UARIS elements}
\defvar{\sigma_r^2}{Noise variance at the legitimate receiver}
\defvar{\sigma_e^2}{Noise variance at the eavesdropper}
\defvar{n_0}{Noise power spectral density}

\defvar{\mathcal{F}}{Feasible impedance set}
\defvar{\mathcal{F}_{\text{sc}}}{Feasible impedance set for SC}
\defvar{\mathcal{F}_{\text{mc}}}{Feasible impedance set for MC}
\defvar{\Delta z}{Step size for the impedance line search}
\defvar{\epsilon}{Phase tolerance for the line search}

\defvar{N_p}{Number of PSO particles}
\defvar{\mathbf{Z}_i}{Candidate impedance matrix of particle $i$}
\defvar{\mathbf{V}_i}{Velocity matrix of particle $i$}
\defvar{\mathbf{X}_i}{Personal best position of particle $i$}
\defvar{\mathbf{G}}{Global best position}
\defvar{\eta}{Inertia weight}
\defvar{c_1}{Cognitive acceleration coefficient}
\defvar{c_2}{Social acceleration coefficient}
\defvar{r_1, r_2}{Uniform random variables in $(0,1)$}
\defvar{T_{\max}}{Maximum number of PSO iterations}
\defvar{T_{\text{es}}}{Early-stopping patience window}
\defvar{\epsilon_{\text{es}}}{Early-stopping tolerance}
\defvar{f_{\text{best}}(\iota)}{Global best objective value at iteration $\iota$}
\defvar{\Delta f_{\text{best}}(\iota)}{Improvement measure at iteration $\iota$}
\defvar{\kappa(\iota)}{Steady-state counter at iteration $\iota$}
\defvar{s}{Laplace variable ($s = j\omega$, used in Appendix)}
\defvar{T_{\text{stop}}}{Realized stopping iteration}

\begin{document}

\title{Underwater Acoustic Reconfigurable Intelligent Surfaces: Practical Modeling, Operating Ranges, and Optimization---A Tutorial\\
}


\author{Robert~Antwi, Omar~Maraqa, Ahmed~A.~Al-Habob,~\IEEEmembership{Senior~Member,~IEEE}, Sylvester~Aboagye,~\IEEEmembership{Member,~IEEE}, and Octavia~A.~Dobre,~\IEEEmembership{Fellow,~IEEE}%

\thanks{This work was supported in part by the Canada Research Chairs Program under Grant CRC-2022-00187, in part by the Canada First Research Excellence Fund (CFREF) Transforming Climate Action under Grant TCA-LRP-20241-MUN-1.3-03, and in part by the CFREF Clean Arctic Shipping Initiative under Grant CFREF-2022-00062. The work of Sylvester Aboagye was supported by the Natural Sciences and Engineering Research Council of Canada (NSERC) through its Discovery Grant Program under Grant RGPIN 2025-05573. (Corresponding author: Octavia A. Dobre.)}%
\thanks{Robert~Antwi, Omar~Maraqa, Ahmed~A.~Al-Habob, and Octavia~A.~Dobre are with the Faculty of Engineering and Applied Science, Memorial University, St. John's, NL A1B 3X5, Canada (e-mail: rantwi@mun.ca; omaraqa@mun.ca; aaaalhabob@mun.ca; odobre@mun.ca).}%
\thanks{Sylvester~Aboagye is with the Department of Electrical and Computer Engineering, University of Guelph, Guelph, ON N1G 2W1, Canada (e-mail: saboagye@uoguelph.ca.)}%

\thanks{\textcopyright~2026 IEEE. Personal use of this material is permitted. Permission from IEEE must be obtained for all other uses, in any current or future media, including reprinting/republishing this material for advertising or promotional purposes, creating new collective works, for resale or redistribution to servers or lists, or reuse of any copyrighted component of this work in other works.}%

\thanks{Digital Object Identifier 10.1109/JIOT.2026.3716543.}%
}


\maketitle
\begin{abstract}
\Acp{uaris} have recently emerged as a promising approach to alleviate the limited coverage, severe attenuation, and low data rates inherent in underwater acoustic systems. While significant progress has been made in \ac{uaris} hardware design, the optimal operating impedance range of each reflecting element---critical for achieving efficient acoustic reflection---remains largely unexplored. 
This tutorial presents a comprehensive framework for modeling, analyzing, and optimizing \ac{uaris}-assisted communication systems. We first discuss the \ac{uaris} element and possible mechanisms to convert between the electrical and acoustic signals. We then present different phase control types. Furthermore, we introduce the equivalent-circuit model, reflection coefficient, amplification factor, and power consumption of the element. We then highlight the noise sources in \ac{uaris}-assisted communication, the hardware stability of the \ac{uaris} element, acoustic channel models, and deployment considerations. Based on the element's model, we exploit resonance characteristics to identify promising impedance ranges for both single- and multi-carrier transmission scenarios. By constraining the impedance search space to high-efficiency regions, the proposed range determination approach maximizes the achievable reflection coefficients and significantly improves the convergence of \ac{uaris} optimization algorithms. To demonstrate its effectiveness, we investigate data rate and secrecy rate maximization problems and develop particle swarm optimization-based solutions. Simulation results confirm notable performance improvements of \ac{uaris}-assisted systems and validate the proposed impedance range determination strategy in enhancing both optimization efficiency and communication performance. Finally, we outline several challenges and future research directions to aid further investigations into \ac{uaris}-assisted underwater networks.
\end{abstract}


\acresetall

\section{Introduction}
\label{sec:introduction}

The \ac{iout} paradigm envisions a heterogeneous network of interconnected underwater devices that supports diverse applications such as environmental monitoring, offshore infrastructure inspection and maintenance, maritime domain awareness and security, and cooperative or autonomous underwater navigation~\cite{yangEnhancingUnderwaterAcoustic2026, padhanAdvancingMaritimeCommunication2026,mohamedSystematicReviewShallowWater2026}. Reliable \ac{uac} is a key enabler of the \ac{iout}~\cite{wangUnderwaterAcousticSpectrum2026, zheng64QAMUnderwaterAcoustic2025,huangHighSpeedBioInspiredCovert2025}, as acoustic signals remain the most viable technology for long-range underwater communication due to the severe attenuation experienced by electromagnetic and optical waves in water~\cite{yangGuardSubcarrierBasedImpulsive2026,kimJointSpectrumSensing2025a,jiangStateoftheArtMediumAccess2018,sunHighDataRateLongRangeUnderwater2022, liaoPerformanceAnalysisAcoustic2024,al-habobRoleAssignmentSpatiallyCorrelated2021,makledSecurityFullDuplexRelayAssisted2022c}.
However, the \ac{uac} channel is fundamentally bandwidth-limited and exhibits spatial variability. In particular, variations in sound speed with depth cause acoustic waves to refract, resulting in shadow zones. These effects result in reduced coverage and system capacity~\cite{gaoUnderwaterAcousticSignal2025,zhangOTFSBasedUnderwaterAcoustic2026a,zhaoMMFFNetMultiNodeFusion2025}.
\Acp{uaris} have recently emerged as a promising approach to mitigating these challenges~\cite{luoUnderwaterAcousticReconfigurable2025}. Specifically, by reflecting incident acoustic waves toward a receiver, \acp{uaris} can create alternative propagation paths that improve signal coverage and data rates.

Each \ac{uaris} consists of multiple controllable elements, capable of modifying the phase of an incident acoustic signal. Inducing appropriate per-element phase shifts enables constructive signal combination at the receiver, thereby enhancing the communication performance~\cite{ghazyIRSAidedSecureReliable2024}.
In a practical \ac{uaris} implementation, several physical considerations must be taken into account to ensure optimal performance. Specifically, per-element phase control can be achieved by adjusting the element's controllable input impedance rather than assuming independent, ideal phase shifts. As will be discussed in Section~\ref{sec:feasible_set_det}, the impedance values must be carefully selected within the promising operating range to maximize the reflection coefficient. This is because certain impedance regions exhibit negligible phase variation accompanied by a significantly reduced reflection coefficient, while others enable a high reflection efficiency and sharp phase variations necessary for effective beamforming. These behaviors arise from the inherent resonance characteristics of practical \ac{uaris} elements and dictate their reflection efficiency.

Despite the critical impact of these physical characteristics, many existing studies rely on idealized conceptual models. For instance, works such as~\cite{ghazyIRSAidedSecureReliable2024} and~\cite{chenJointOptimizationCommunication2024} analyze \ac{uaris}-assisted physical-layer security under the assumption of independent phase and magnitude control. By designing algorithms under the assumption of an unconstrained operational range, these studies neglect the hardware-level physics, most notably the electromechanical resonance and the magnitude-phase coupling characteristic of piezoelectric transducers. As a result, they do not consider the magnitude-phase coupling and limited phase control that stem from the negligible phase variation far from resonance. In contrast, hardware implementations based on piezoelectric transducers, such as those in~\cite{sunHighDataRateLongRangeUnderwater2022} and~\cite{wangDesigningAcousticReconfigurable2023}, and further advanced in~\cite{shiFullPhaseRangeAcousticRIS2025}, employ a physics-informed model. In this model, the reflection coefficient is determined by a variable impedance that jointly controls both its phase and magnitude. However, while the authors of~\cite{wangDesigningAcousticReconfigurable2023} identify resonance as the primary condition for effective reflection, they do not provide a procedure for determining the promising impedance range required for practical, continuous-phase optimization. 
Without guidance, optimization problems default to searching the full available range of the impedance. This will include regions of negligible phase variation into the optimization search space, ultimately degrading the reflection efficiency of the \ac{uaris} elements.
Furthermore, their proposed resonance-based condition would not work for \ac{sc} systems since it would imply the same impedance, and consequently, the same phase for all \ac{uaris} elements.
To the best of our knowledge, this is the first tutorial that addresses such gaps by developing analytical foundations required to enable practical deployment and efficient optimization of \ac{uaris}-assisted networks. By identifying impedance regions characterized by high reflection efficiency and consequently constraining the optimization search space, the proposed technique reduces the computational burden on resource-limited underwater nodes. This makes it particularly suitable for the energy-constrained and delay-sensitive devices envisioned in \ac{iout} networks~\cite{zhaoPUCRCPSOBasedUnequal2025}. Specifically, this paper:
(1) provides insights into the behavior of practical \acp{uaris}, including phase-magnitude coupling and limited phase ranges; 
(2) proposes a technique to determine appropriate operating ranges for the \ac{uaris} control parameter (impedance); and 
(3) presents representative case studies demonstrating the optimization of \ac{uaris}-assisted communication systems through data rate and secrecy rate maximization frameworks.

The main contributions of this work are summarized as follows:
\begin{enumerate}
    \item We present a comprehensive overview of \ac{uaris} fundamentals, covering element architecture, acoustic-electrical transduction mechanisms, phase control techniques, element modeling, noise and hardware stability, acoustic channel models, and practical deployment considerations.

    \item We propose a technique for identifying promising operating ranges of the \ac{uaris} control parameter (impedance). The technique exploits the resonance characteristics of the \ac{uaris} element to compute impedance ranges that achieve high reflection efficiency without sacrificing the overall system performance, while reducing the convergence time of \ac{uaris}-assisted optimization problems. The promising operating-range identification allows researchers to exclude impedance values that would otherwise degrade the reflection performance of \ac{uaris}.

    \item We consider data and secrecy rate maximization in \ac{uaris}-assisted systems and develop a \ac{pso} algorithm tailored for these problems. The algorithm is utilized to optimize the impedance matrix of the \ac{uaris}. The secrecy rate formulation is further extended by incorporating an imperfect \ac{csi} model for the eavesdropper. We demonstrate that the reduced impedance range employed in the proposed technique achieves data and secrecy rates comparable to those of a wider impedance range.

    \item We evaluate the proposed impedance range determination in \ac{sc} and \ac{mc} scenarios. Through numerical results, we demonstrate that the \ac{uaris}-assisted channel maintains an improved performance when compared to the direct channel in both data rate and secrecy rate, confirming the applicability of the proposed approach to \ac{sc} and \ac{mc} deployments. 

    \item We outline several challenges and future research directions encompassing both hardware-centric aspects and system-centric considerations. The hardware-centric aspects focus on the implementation of \ac{uaris} elements, and the system-centric considerations focus on the wider communication system.
\end{enumerate}
The remainder of this paper is organized as follows. \Cref{sec:background} presents the \ac{uaris} element hardware classification and equivalent-circuit modeling. \Cref{sec:system_context} discusses the \ac{uaris} within the underwater communication system, covering channel modeling, and deployment considerations. \Cref{sec:feasible_set_det} introduces the resonance phenomena that underpin the determination of a promising operating range for the \ac{uaris} elements. \Cref{sec:case_study} formulates the data and secrecy rate case studies. \Cref{sec:results_and_discussions} analyzes numerical results for the \ac{sc} and \ac{mc} scenarios. \Cref{sec:open_research} outlines challenges and future research directions, and \cref{sec:conclusion} concludes the paper.



\section{\ac{uaris} Element: Hardware and Modeling}
\label{sec:background}
The building block of a \ac{uaris} is an element that converts between the electrical and acoustic domains (transduction). Therefore, in this section, we examine possible transduction mechanisms for a \ac{uaris} element design consideration. We also present different phase control types. In addition, we introduce models that characterize the behavior of an individual element, including its equivalent circuit, reflection coefficient, amplification factor, and power consumption. Finally, we highlight the noise sources that arise in a \ac{uaris}-assisted communication system, as well as the hardware stability of the \ac{uaris} element.

\begin{figure*}
    \centering
    \includegraphics[width=0.9\linewidth]{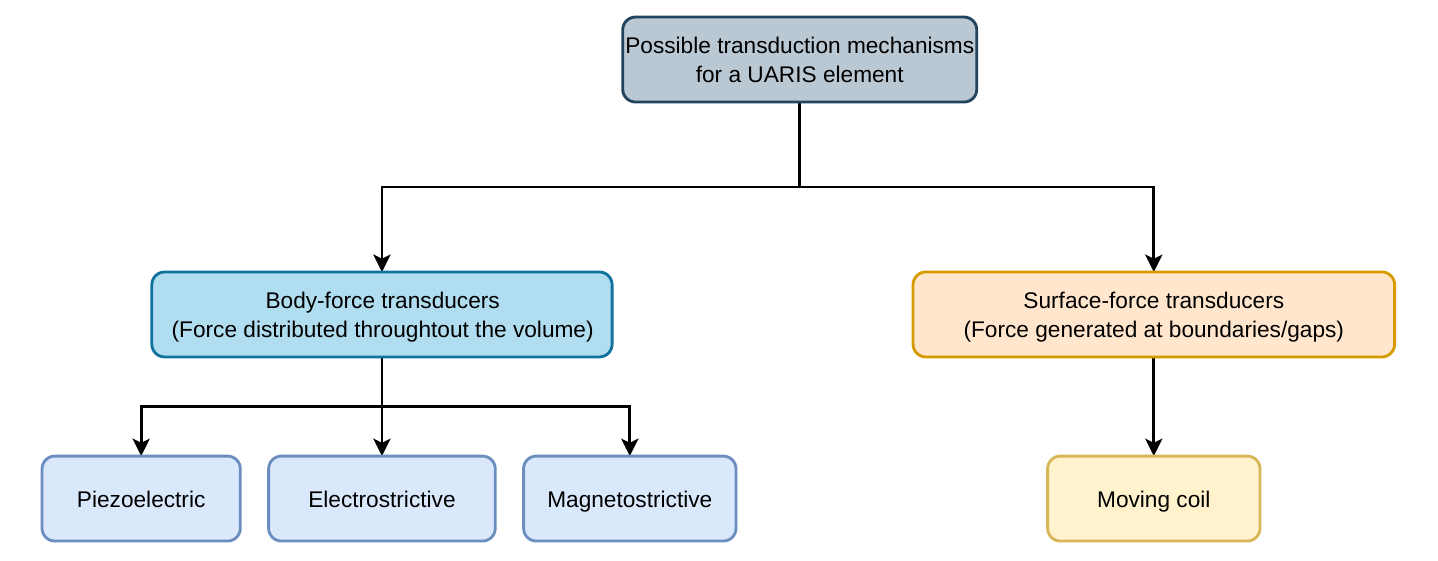}
    \caption{Possible transduction mechanisms for a \ac{uaris} element~\cite{butlerTransducersArraysUnderwater2016}.}
    \label{fig:transduction_mechanisms}
\end{figure*}
\subsection{Transduction Mechanisms}
\label{sec:transduction_types}
A transducer is a device that converts energy from one form to another. \ac{uaris} systems require bidirectional conversion between electrical and acoustic energy~\cite{zhangHighEfficiencyBroadbandElectroacoustic2025,yangControllableTTypeBroadband2024}. Four transduction mechanisms are relevant to \ac{uaris} design. These mechanisms are typically divided into two categories, namely, body-force and surface-force transducers~\cite{butlerTransducersArraysUnderwater2016}, as shown in \cref{fig:transduction_mechanisms}. In body-force transducers, energy conversion is achieved by motion of the entire transducer element. This category comprises piezoelectric, electrostrictive, and magnetostrictive devices. Conversely, surface-force transducers induce mechanical motion only at a boundary, with the moving-coil transducer being an example of this class.

To select among the transducers discussed above, several criteria must be satisfied~\cite{wangDesigningAcousticReconfigurable2023}. The transducer (i) must be compact to enable a large \ac{uaris}, (ii) must support conversion between acoustic and electrical energy so that the same element can both sense and re-radiate, (iii) must withstand the hydrostatic pressure at the target deployment depth, and (iv) must be controllable so that the phase of the re-radiated signal can be tuned. \Cref{tab:transduction_mechanisms} presents a comparison of four transduction mechanisms. In the following, we examine these transduction mechanisms in detail.

\subsubsection{Piezoelectric}
\label{sec:trans_piezo}
Piezoelectric transducers undergo a physical deformation when an electric field is applied to them. In the \ac{uaris} setting, this deformation is responsible for generating the acoustic signal. Conversely, when a mechanical force is applied, an electric field is induced~\cite{butlerTransducersArraysUnderwater2016}, which is the mechanism by which the transducer senses an incident acoustic signal. Moreover, piezoelectric transducers are compact~\cite{abdullahDesignWidebandTonpilz2021}, which makes them well-suited for building large \ac{uaris}. In addition, they can tolerate high hydrostatic pressures, enabling operation in both shallow and deep water. Finally, they allow easy control through adjustments of the impedance at their terminals. Piezoelectric transducers have become the dominant choice in the \ac{uaris} literature because they satisfy all of these requirements, with the Tonpilz transducer being a typical implementation~\cite{wangDesigningAcousticReconfigurable2023, gouDualFrequencyImpedanceMatching2026, shiFullPhaseRangeAcousticRIS2025}.

\subsubsection{Electrostrictive}
\label{sec:trans_electrostrictive}
Electrostrictive transducers function in a manner analogous to piezoelectric devices with respect to their transduction mechanism. However, when an electric field is applied, the resulting mechanical deformation is proportional to the square of the applied field~\cite{butlerTransducersArraysUnderwater2016}. This square dependence introduces distortion into the acoustic signal. A common way to reduce this distortion is to apply a \ac{dc} bias. However, in \ac{uaris} systems, the need for a \ac{dc} bias increases overall power consumption. Consequently, these factors restrict the suitability of electrostrictive transducers for \ac{uaris} applications.

\subsubsection{Magnetostrictive}
\label{sec:trans_magneto}
Unlike the transduction mechanisms discussed earlier, magnetostrictive transducers operate using magnetic fields. An external magnetic field generates mechanical deformation, and vice versa~\cite{gaoDynamicModelingOptimization2025}. Similar to electrostrictive transducers, the relationship between the applied magnetic field and the resulting mechanical force is quadratic. Consequently, a magnetic bias is required for their operation. The need for permanent magnets makes large \ac{uaris} arrays bulky and difficult to design~\cite{butlerTransducersArraysUnderwater2016}.
\subsubsection{Moving Coil}
\label{sec:trans_movingcoil}
A moving-coil transducer is a magnetic transducer that operates similarly to a loudspeaker. That is, it employs a coil that moves within the magnetic field of a permanent magnet. When an electric field is applied to the coil's terminals, it causes the coil to move and thereby generate acoustic signals. Conversely, motion of the coil within the magnetic field induces an electric field at the terminals~\cite{qiFabricationMovingCoilTypePDMSBased2023}. However, the combined coil–magnet structure is relatively large and bulky, which limits its suitability for large-scale \ac{uaris} implementations.

\begin{table*}[!t]
    \centering
    \scriptsize
    \setlength{\tabcolsep}{4pt}
    \caption{Comparison of possible transduction mechanisms against the \ac{uaris} element requirements~\cite{butlerTransducersArraysUnderwater2016,wangDesigningAcousticReconfigurable2023}.}
    \label{tab:transduction_mechanisms}
    \begin{tabular}{p{0.18\linewidth} p{0.14\linewidth} p{0.60\linewidth}}
        \toprule
        \textbf{Mechanism} & \textbf{Bias} & \textbf{Suitability for \ac{uaris}} \\
        \midrule
        Piezoelectric & None & Highly suitable; it is compact, pressure-tolerant, and easily controlled via impedance. \\
        Electrostrictive & Electrical & Limited suitability; \ac{dc} bias requirement increases power consumption. \\
        Magnetostrictive & Magnetic & Unsuitable for compact \ac{uaris}; bulky permanent magnets required for biasing hinder large \ac{uaris} design. \\
        Moving coil & None & Unsuitable for large \ac{uaris}; physically bulky, making it impractical for large \ac{uaris}. \\
        \bottomrule
    \end{tabular}\\
\end{table*}

\label{sec:active_vs_passive}

\subsection{Phase Control Types}
\label{sec:phase_control}
To enable the \ac{uaris} to reflect incident signals, the reflection phase of each \ac{uaris} element must be adjusted by tuning its associated control parameter. The phase control can be continuous or discrete. 
\begin{itemize}
    \item Continuous phase control: In the case of continuous phase control, the phase can be varied continuously over the possible range~\cite{wangDesigningAcousticReconfigurable2023}. This allows the \ac{uaris} to induce an arbitrary phase on the reflected signal, thereby enabling precise beamforming. Nevertheless, they are more complex to implement than their discrete counterparts.
    \item Discrete phase control: In discrete phase control, the phase assumes a value from a finite set of predefined values~\cite{luoUnderwaterAcousticReconfigurable2025}. They are comparatively easy to implement. However, they may cause the \ac{uaris} to misalign the acoustic signal at the receiver, leading to performance degradation~\cite{wuBeamformingOptimizationWireless2020,hibiIRSAidedNearFieldCommunication2025}.
\end{itemize}

\subsection{Tonpilz Element Architecture}
\label{sec:tonpilz_arch}
\begin{figure}[t]
    \centering
    \includegraphics[width=0.5\linewidth]{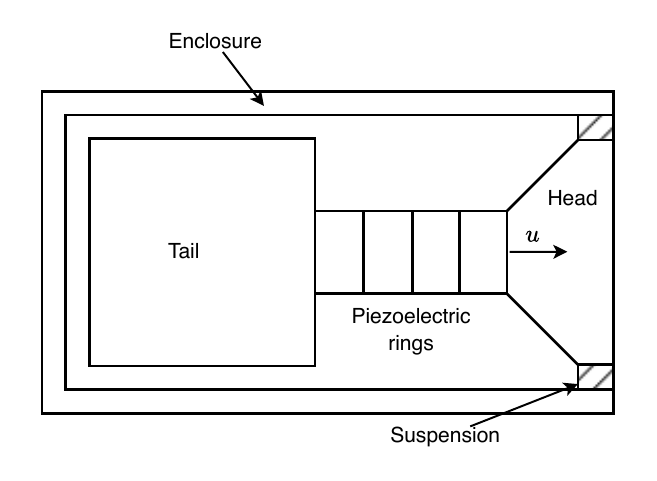}
    \caption{Tonpilz transducer~\cite{gouDualFrequencyImpedanceMatching2026}.}
    \label{fig:tonpilz_transducer}
\end{figure}

Each \ac{uaris} element is realized using a Tonpilz transducer~\cite{wangDesigningAcousticReconfigurable2023} which operates via the piezoelectric transduction mechanism. It consists of three main components: a head mass, a tail mass, and piezoelectric rings, as illustrated in \cref{fig:tonpilz_transducer}. From a mechanical perspective, the piezoelectric rings behave as a spring, while the head mass acts as a lumped mass, together forming a mass-spring system. When an electrical potential that changes with time is applied across the terminals of the piezoelectric rings, they deform mechanically, causing the head mass to move with velocity $u$ and generate acoustic pressure in the surrounding water. In contrast, when an incident acoustic wave impinges on the head mass, it induces mechanical motion that is transferred to the piezoelectric rings. This results in an electrical voltage across the piezoelectric terminals. The surface of the head mass that directly interacts with the surrounding water and radiates acoustic energy is called the piston.
To achieve controllable acoustic reflection, each \ac{uaris} element converts the incident acoustic energy into an electrical signal, alters its phase, amplifies it, and re-radiates the electrical signal back into an acoustic signal. Controllable phase manipulation before re-radiation is achieved by connecting a variable impedance across the piezoelectric rings. Adjusting the variable impedance via a microcontroller modifies the transducer's total impedance, thereby altering its magnitude and phase, and inducing the desired phase shift in the re-radiated acoustic signal. 

\subsection{Equivalent Circuit Model}
\label{sec:equiv_circuit}
\begin{figure}[t]
    \centering
    \includegraphics[width=0.99\linewidth]{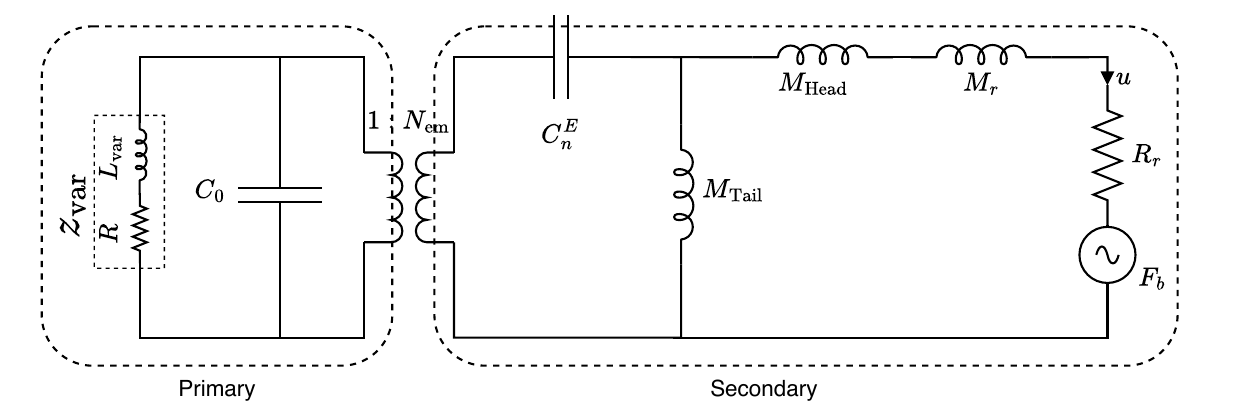}
    \caption{\ac{uaris} element's equivalent circuit~\cite{wangDesigningAcousticReconfigurable2023}.}
    \label{fig:equivalent_circuit}
\end{figure}

To analytically characterize a \ac{uaris} element, it is necessary to model the transducer's electrical and mechanical interactions. An equivalent electrical circuit provides a physically meaningful representation of these interactions by mapping mechanical quantities, such as mass, to their corresponding electrical analogs. This circuit-based representation facilitates the formulation of a mathematical model for the \ac{uaris} element, which can then be employed to derive expressions for important quantities, including the reflection coefficient.
\Cref{fig:equivalent_circuit} illustrates the equivalent electrical circuit corresponding to the \ac{uaris} element shown in \cref{fig:tonpilz_transducer}. The inductances $M_{\text{Head}}$ and $M_{\text{Tail}}$ represent the head and tail masses, respectively, while $M_r$ and $R_r$ correspond to the reactance and resistance of the radiating element, respectively, and can be defined as~\cite{wangDesigningAcousticReconfigurable2023}
\begin{equation}
\label{eq:mr}
    M_r = \frac{\rho_w c_w A_p H_1 (2 \beta a_p)}{\omega \beta a_p},
\end{equation}
\begin{equation}
    \label{eq:rr}
    R_r = \rho_w c_w A_p \left [ 1 - \frac{J_1 (2 \beta a_p)}{\beta a_p} \right],
\end{equation}
where $\rho_w$ and $c_w$ denote the density and sound speed of seawater, while $A_p$ and $a_p$ represent the area and radius of the piston, respectively. Furthermore, $\beta$ is the wave number at angular frequency $\omega$, and $H_1(x)$ and $J_1(x)$ refer to the first-order Struve and Bessel functions, respectively, which are defined as~\cite{olverNISTHandbookMathematical2010}
\begin{equation}
    H_1\left(x\right)=\left(\frac12x\right)^2\sum_{\ell=0}^{\infty}\frac{\left(-1\right)^{\ell}\left(\frac12x\right)^{2\ell}}{\gamma\left(\ell+\frac32\right)\gamma\left(\ell+\frac52\right)},
\end{equation}
\begin{equation}
    J_1\left(x\right)=\left(\frac12\right)\sum_{\ell=0}^{\infty}\left(-1\right)^{\ell}\frac{\left(\frac14x^2\right)^{\ell}}{\ell!\gamma\left(2+\ell\right)},
\end{equation}
where the Gamma function is given by
\begin{equation}
    \gamma(z) = \int_0^{\infty} t^{z-1} e^{-t} \, dt \quad \text{for } \Re(z) > 0.
\end{equation}

\subsection{Reflection Coefficient}
\label{sec:refl_coef_subsec}
The control parameter of each element, denoted as $z_{\text{var}}$, consists of a fixed resistive component in series with a variable inductance~\cite{wangDesigningAcousticReconfigurable2023}, as shown in \cref{fig:equivalent_circuit}. By adjusting $z_{\text{var}}$, the reflection coefficient of the element can be controlled. The reflection coefficient is defined as~\cite{wangDesigningAcousticReconfigurable2023}
\begin{align}
    \Gamma_{\alpha}\bigl(z_{\text{var}},\omega\bigr)
&= \frac{j\alpha}{2}\,
   \frac{\rho_w c_w \beta a_p^2 D_a A_p}
        {z_{\text{Total}}\bigl(z_{\text{var}},\omega\bigr)},
\label{eqn:refl_coef}
\end{align}
where $D_a$ is the diffraction constant and $\alpha$ is the amplification factor, and is discussed in Section~\ref{sec:power_efficiency}.
The total impedance as seen from the secondary side of the equivalent circuit is given as~\cite{wangDesigningAcousticReconfigurable2023}
\begin{align}
z_{\text{Total}}\bigl(z_{\text{var}},\omega\bigr)
&= 
\frac{
\left(
\displaystyle
\frac{N_{\text{em}}^{2} z_{\text{var}}}
     {j\omega C_{0}\!\left(z_{\text{var}} + \tfrac{1}{j\omega C_{0}}\right)}
+ \frac{1}{j\omega C_{n}^{E}}
\right)
j\omega M_{\text{Tail}}
}{
\displaystyle
\frac{N_{\text{em}}^{2} z_{\text{var}}}
     {j\omega C_{0}\!\left(z_{\text{var}} + \tfrac{1}{j\omega C_{0}}\right)}
+ \frac{1}{j\omega C_{n}^{E}}
+ j\omega M_{\text{Tail}}
} +
\nonumber\\[6pt]
&\quad j\omega M_{\text{Head}} + j\omega M_{r} + R_{r},
\label{eqn:total_impedance}
\end{align}

The parameter $C_n^E$ is the mechanical compliance of the piezoelectric rings, and $N_{\text{em}}$ is the electromechanical turns ratio. The capacitance of the piezoelectric rings is modeled as $C_0$. The equivalent circuit parameters and the total impedance $z_{\text{Total}}(z_{\text{var}},\omega)$ presented in this section provide the analytical foundation required to determine an element's promising impedance range.

\subsection{Amplification Factor and Power Consumption}
\label{sec:power_efficiency}
An active \ac{uaris} incorporates power amplifiers to enable amplification of the reflected signal. The amplification factor $\alpha$ in \eqref{eqn:refl_coef} characterizes the extent to which the reflected acoustic signal is amplified~\cite{wangDesigningAcousticReconfigurable2023}. The amplification factor can be defined as~\cite{butlerTransducersArraysUnderwater2016}
\begin{equation}
    \alpha = \sqrt{\frac{p\, \eta_{\text{ea}}}{p_{\text{inc}}}},
    \label{eq:alpha_def}
\end{equation}
where $p$ denotes the input electrical power, $\eta_{\text{ea}}\in[0,1]$ is the efficiency, and $p_{\text{inc}}$ denotes the incident acoustic power. The efficiency \(\eta_{\text{ea}}\) is the fraction of the electrical power that is converted into acoustic power. Therefore, the power consumed by the active element is \(1 - \eta_{\text{ea}}\). Moreover, piezoelectric transducers are capacitive and consume power only when the element's phase is changed.

\subsection{Noise Sources}
\label{sec:noise}
The noise at the receiver of an active \ac{uaris}-aided link consists of three components, namely, ambient ocean noise at the receiver, receiver self noise, and amplified \ac{uaris} noise.

\begin{itemize}
    \item Ambient ocean noise at the receiver: This noise arises from the motion of surface waves, marine organisms, and human activities~\cite{egbewandeEffectDirectionalAmbient2022}, and is subsequently picked up by the receiver.
    \item Receiver self noise: This is the noise that is generated by the electronics in the receiver~\cite{zhangDesignAnalysisMEMS2025}.
    \item Amplified \ac{uaris} noise: This noise consists of the ocean ambient noise that is picked up by the active \ac{uaris} element, amplified, and re-radiated together with the intended acoustic signal~\cite{wangDesigningAcousticReconfigurable2023}.
\end{itemize}

\subsection{Hardware Stability}
\label{sec:loop_stability}
An active \ac{uaris} element detects the incident wave and re-radiates the amplified version. Hence, a fraction of the output leaks back into its input, similar to how a microphone placed too close to a loudspeaker picks up its own amplified output. This leakage forms an acoustic feedback loop, causing the element to oscillate when the loop gain exceeds unity. These oscillations cause instability and make the element ineffective for signal reflection. Similarly, amplified output from other elements can result in the same phenomenon. A possible mitigation is to use adaptive feedback control~\cite{kuoApplicationsAdaptiveFeedback2003,tian-zeApplicationVariableStep2023,zhangAdaptiveActiveControl2025}. In this approach, the acoustic leakage path is continuously estimated and subtracted from the signal prior to re-radiation.


\section{\ac{uaris} Channel Modeling, Deployment Considerations, and Simulation Platforms}
\label{sec:system_context}
Having characterized the individual \ac{uaris} element, we now discuss the \ac{uaris} within the underwater communication system. In this section, we discuss (i) acoustic channel models that describe the propagation paths linking the transmitter, the \ac{uaris}, and the receiver, and (ii) deployment considerations.

\subsection{Channel Modeling Categories}
\label{sec:channel_modeling_cats}
The acoustic channel linking the transmitter, the \ac{uaris}, and the receiver is determined by the physical deployment conditions, and the selection of an appropriate channel model depends fundamentally on whether the communication will occur in shallow or deep water~\cite{saiganeshMachineLearningBased2022}.

\begin{itemize}
    \item Shallow water: Acoustic energy undergoes multiple reflections at the sea surface and seabed, resulting in multipath propagation~\cite{saiganeshMachineLearningBased2022}. In many practical scenarios, the speed of sound with depth (sound-speed profile) can be assumed as constant along the propagation path, such that acoustic signals follow approximately straight paths~\cite{yangQuasiDeterministicChannelModel2024}.
    \item Deep water: In deep water, sound speed varies with depth. This variation causes acoustic signals to refract, curving their paths and creating regions that signals do not reach~\cite{kuselComparisonPropagationModels2019}.
\end{itemize}

The existing literature classifies channel models into three categories~\cite{yangQuasiDeterministicChannelModel2024}, namely, deterministic, stochastic, and quasi-deterministic models.
\begin{itemize}
    \item Deterministic models: In these models, numerical solvers are used to compute the channel's response using specified sound-speed profiles, and other factors such as the shape of the ocean floor (bathymetry)~\cite{kuselComparisonPropagationModels2019}. Examples of the deterministic models include Bellhop, KRAKEN, OASES, and RAM. Since these models are very accurate, they are computationally complex and are suitable for scenarios where the propagation environment is well known.
    \item Stochastic models: Geometry-based stochastic models (GBSMs) compute the channel's response using the communication system's geometry in addition to random models whose statistical properties are tuned to match empirical measurements~\cite{yangQuasiDeterministicChannelModel2024}. Since these models are less accurate than deterministic models, they are suitable when the propagation environment is not well known.
    \item Quasi-deterministic models: Quasi-deterministic models combine deterministic models, such as ray-tracing, and a stochastic model that characterizes the signal in the propagation environment~\cite{yangQuasiDeterministicChannelModel2024}. This hybrid model is typically more accurate than purely stochastic models. In the \ac{uaris} setting, a possible use case is using deterministic models for the direct propagation channel, combined with a geometry-based stochastic model for the per-element transmitter-to-\ac{uaris} and \ac{uaris}-to-receiver channels~\cite{wangDesigningAcousticReconfigurable2023}.
\end{itemize}

\subsection{Deployment Considerations}
\label{sec:deployment}
When deploying a \ac{uaris} for underwater communications, it is essential to account for practical considerations that can affect the system's performance~\cite{puMLARISMultilayerUnderwater2026}. These considerations can be grouped into factors that should be considered during deployment and those that arise during operation. The following factors should be considered during deployment:
\begin{itemize}
    \item \ac{uaris} mounting: The \ac{uaris} can be installed on rigid frames fixed to the seabed, connected to existing subsea structures, or mounted on autonomous underwater vehicles. If the frame has an irregular body, it will diffract the acoustic signal and alter the \ac{uaris} parameters~\cite{tanDeploymentAcousticReconfigurable2025}. These effects can be reduced by designing the \ac{uaris} support frames with smooth, curved surfaces~\cite{aronovAnalysisUnidirectionalBroadband2012}.
    \item Power delivery: Active \acp{uaris} require a dedicated electrical power source for operation, which can be supplied by onboard batteries. However, recharging onboard batteries can be difficult~\cite{liaoPerformanceAnalysisAcoustic2024}. To reduce or avoid the need for manual recharging, integrated energy-harvesting technologies can be employed. Alternatively, power may be delivered through a tethered cable~\cite{woolseyLiveViewCameraSystem2024}.
    \item Manufacturing tolerance: Due to manufacturing tolerances~\cite{butlerTransducersArraysUnderwater2016}, individual elements within the same \ac{uaris} can exhibit different parameter values. These variations can influence the efficiency of signal reflection. Performing an in-water calibration of the element parameters can help compensate for these effects.
\end{itemize}
The following factors should be considered after the \ac{uaris} has been deployed:
\begin{itemize}
    \item \ac{uaris} orientation: Anchored \acp{uaris} are vulnerable to drift driven by ambient water currents; the resulting uncertainty in their orientation directly alters the incidence and reflection angles, which in turn affects beamforming~\cite{puMLARISMultilayerUnderwater2026}. Inertial measurement units can be used to monitor the \ac{uaris} orientation and support real-time correction of misalignment caused by such drift~\cite{chowdhuryIntegratedTrackingTechnique2026}.
    \item Biological factors: Once a \ac{uaris} is deployed, biological organisms gradually accumulate on its surfaces over time~\cite{delauneyBiofoulingProtectionMarine2010,chakrabortySustainableAntifoulingCoating2026,sahooAntibiofoulingCoatingsMarine2025}. This buildup eventually modifies the \ac{uaris}'s parameters and degrades its performance. Regular maintenance of the \ac{uaris} can be used to counteract these effects.
\end{itemize}


\section{Resonance-Based Impedance Range Determination}
\label{sec:feasible_set_det}
\begin{figure}[]
    \centering
    \includegraphics[width=0.75\columnwidth]{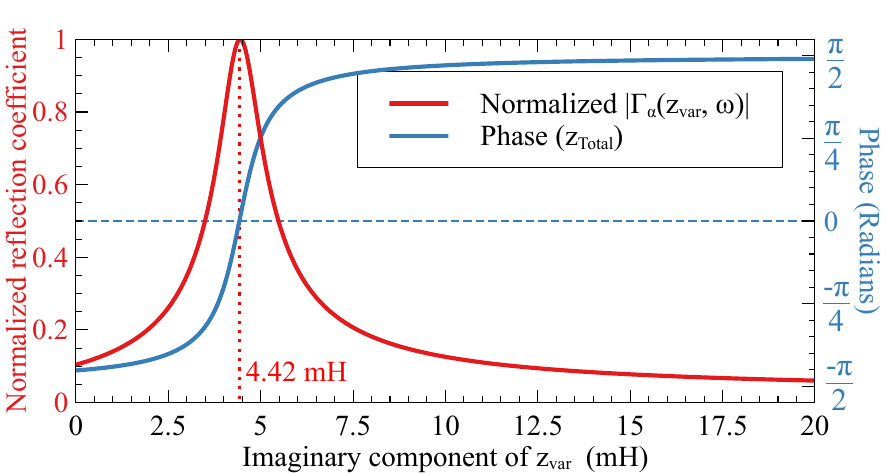}
    \caption{Phase of total impedance and normalized magnitude of the reflection coefficient at 50~kHz. Simulation parameters are provided in \cref{tab:simulation_parameters}.}
    \label{fig:refl_impedance_phase_ind}
\end{figure}

This section examines the operational characteristics of the \ac{uaris} element and outlines the resonance principles and electrical conditions required to maximize the reflection efficiency. Furthermore, it presents a method for determining the feasible impedance ranges, denoted by the set $\mathcal{F}$, for both \ac{sc} and \ac{mc} scenarios. The effective operation of the \ac{uaris} requires selecting the impedance $z_{\text{var}}^{m,n}$ of the $(m,n)$-th element from the feasible set $\mathcal{F}$, which specifies the allowable impedance range for the \ac{sc} and \ac{mc} scenarios, denoted by $\mathcal{F}_{\text{sc}}$ and $\mathcal{F}_{\text{mc}}$, respectively. For notational convenience, we omit the element-specific index and employ the simplified notation \( z_{\text{var}} \) whenever the context does not necessitate an explicit reference to an individual element.
As shown in \cref{fig:equivalent_circuit}, $z_{\text{var}}$ is implemented as a series combination of a resistor and an inductor. To maximize reflection efficiency, it is therefore necessary to identify the promising operating range for $z_{\text{var}}$. Since the resistive component of the impedance is fixed, variations in the \ac{uaris} elements' response depend on the imaginary part of $z_{\text{var}}$, which directly determines the phase of the total impedance and, consequently, the reflected wave.
\Cref{fig:refl_impedance_phase_ind} shows the normalized reflection coefficient magnitude and the phase of the total impedance as the imaginary component of $z_{\text{var}}$ is varied. We first examine the behavior of the reflection coefficient magnitude. It can be seen that this magnitude increases with the imaginary part of $z_{\text{var}}$, reaches a peak, and then decreases; impedance values far from this peak yield significantly lower reflection coefficients.
Consequently, if the impedance range is not appropriately chosen, regions corresponding to high reflection efficiency may be excluded. This leads to severe attenuation of the incident acoustic signal, rendering the \ac{uaris} ineffective and providing little to no improvement in key system performance metrics, such as data rate.
One approach to selecting the impedance range is to adopt an extensive range of typical values (which we refer to as \emph{full range}) used in acoustic hardware design, which are likely to include the optimal operating region and are consistent with ranges reported in existing studies~\cite{tianHybridImpedanceMatching2023,gouBroadbandImpedanceMatching2023}. 
However, since each of the \ac{uaris} elements' impedance is continuous, $z_{\text{var}} \in [z_{\text{var}}^{\min}, z_{\text{var}}^{\max}]$ the resulting search space is defined for all elements over the Cartesian product $[z_{\text{var}}^{\min}, z_{\text{var}}^{\max}]^{MN}$, which constitutes a high-dimensional continuous search space. As the \ac{uaris} dimensions increase, this space grows rapidly, resulting in a large search space for typical optimization problems. 
To address this, we can leverage the \ac{uaris} elements' resonance to reduce the search space size while maintaining an acceptable performance. 

Resonance in a \ac{rlc} circuit occurs when the magnitudes of the inductive and capacitive reactances are equal, i.e., $X_L = X_C$. Since inductive and capacitive reactances have opposite signs, they cancel each other, making the impedance purely real. At resonance, the total impedance of the circuit is therefore purely real, and its phase (or equivalently, its imaginary component) is zero. In the context of the \ac{uaris} element, the resonance condition is applied to the total impedance \eqref{eqn:total_impedance} of the equivalent circuit shown in \cref{fig:equivalent_circuit}.
Importantly, due to the frequency-dependent electromechanical coupling inherent to the transducer, changes in $z_{\text{var}}$ simultaneously affect both the phase and magnitude of the total impedance. Since the reflection coefficient depends on the total impedance via~\eqref{eqn:refl_coef}, changing the variable impedance alters the magnitude and phase of the reflection coefficient, as can be seen in \cref{fig:refl_impedance_phase_ind}.

Although the total impedance phase is zero at resonance, the neighborhood of the resonant point exhibits sharp phase variations, while regions farther away exhibit negligible phase variation, as illustrated in \cref{fig:refl_impedance_phase_ind}. The rapid phase variation near the resonant point enables the \ac{uaris} element to realize a sufficient range of phase shifts for effective beamforming.
In contrast, when the selected impedance lies outside the resonant region, both phase tunability and reflection efficiency degrade significantly. Consequently, identifying the resonant point of each \ac{uaris} element is a critical prerequisite for achieving effective phase control and efficient signal reflection.
In the sequel, we discuss how to leverage resonance to determine the promising impedance range for operating the \ac{uaris}. We will first discuss how to choose the impedance range in the \ac{sc} scenario, and then extend it to the \ac{mc} scenario.

\begin{algorithm}[t]
\caption{Resonance-based impedance range determination for \ac{uaris} in a \ac{sc} scenario.}
\label{alg:feasible_range_narrowband}
\begin{algorithmic}[1]
\REQUIRE Operating angular frequency $\omega$, impedance limits 
$\{z_{\text{var}}^{\min}, z_{\text{var}}^{\max}\}$, phase tolerance $\epsilon$, step size $\Delta z$;
\ENSURE \ac{sc} impedance set $\mathcal{F}_{\text{sc}}$;

\STATE \textbf{Resonant impedance computation:}
\STATE Compute the resonant impedance $z_{\text{var}}^{0}$ based on \eqref{eqn:resonant_inductance};

\STATE \textbf{line search for feasible bounds:}

\STATE Initialize $z_{\text{var}} \gets z_{\text{var}}^{0}$;
\WHILE{$z_{\text{var}} \geq z_{\text{var}}^{\min}$}
    \STATE Compute total impedance $z_{\text{Total}}(z_{\text{var}}, \omega)$ via \eqref{eqn:total_impedance};
    \STATE Evaluate phase $\phi \gets \angle z_{\text{Total}}(z_{\text{var}}, \omega)$;
    \IF{$|\phi| \geq \pi/2 - \epsilon$}
        \STATE $z_{\text{var}}^{\text{low}} \gets z_{\text{var}}$;
        \STATE \textbf{break}
    \ENDIF
    \STATE $z_{\text{var}} \gets z_{\text{var}} - j\,\Delta z$;
\ENDWHILE

\STATE $z_{\text{var}}^{\text{up}} \gets \min \left (z_{\text{var}}^{0} + \bigl(z_{\text{var}}^{0} - z_{\text{var}}^{\text{low}}\bigr), z_{\text{var}}^{\max} \right)$;

\STATE \textbf{return} $\mathcal{F}_{\text{sc}} = [z_{\text{var}}^{\text{low}}, z_{\text{var}}^{\text{up}}]$;
\end{algorithmic}
\end{algorithm}

\subsection{Impedance Range for Single-Carrier (SC) Systems}
The impedance range determination procedure, summarized in \cref{alg:feasible_range_narrowband}, centers on identifying the resonant impedance $z_{\text{var}}^{0}$ (Line 2). At the resonance point, the total impedance becomes purely real, and the corresponding resonant inductance, $L_{\text{var}}^{0}$ is given by (see Appendix~\ref{app:derivation_Lvar} for the derivation)
\begin{equation}
\label{eqn:resonant_inductance}
    L_{\text{var}}^0 = \frac{1 - \omega^2 C_n^E M_{\text{eq}}}{\omega^2\left[N_{\text{em}}^2 C_n^E + C_0(1 - \omega^2 C_n^E M_{\text{eq}})\right]},
\end{equation}
where $M_{\text{eq}}$ is the parallel combination of the masses in the secondary side of \cref{fig:tonpilz_transducer}, defined as 
\begin{equation}
\label{eq:m_eq}
    M_{\text{eq}}
= \frac{M_{\text{Tail}}(M_{\text{Head}} + M_r)}
{M_{\text{Tail}} + M_{\text{Head}} + M_r}.
\end{equation}
After computing the resonant impedance $z_{\text{var}}^0 = R + j\omega L_{\text{var}}^0$ using \eqref{eqn:resonant_inductance}, a line search approach~\cite{palaRobustSecureMultiUser2025} (Lines 3--13) is employed to determine the lower bound of the impedance range. 
The line search exploits the monotonic dependence of the total impedance phase on $z_{\text{var}}$'s imaginary component, yielding a computationally efficient and deterministic method to locate the high-efficiency impedance range. 
The objective is to find the impedance value corresponding to the minimum phase shift of the \ac{uaris} element.
Starting from $z_{\text{var}}^{0}$, the algorithm iteratively decreases the imaginary component of $z_{\text{var}}$ in steps of size $\Delta z$, while ensuring that the impedance remains non-zero and within the predefined limits $[z_{\text{var}}^{\min}, z_{\text{var}}^{\max}]$. At each step, the total impedance $z_{\text{Total}}(z_{\text{var}}, \omega)$ is evaluated, and its phase $\phi$ is computed. The lower bound $z_{\text{var}}^{\text{low}}$ occurs when $|\phi|$ reaches $\pi/2$ within a specified tolerance $\epsilon$. As a result, this line search runs for at most $S = (z_{\text{var}}^0 - z_{\text{var}}^{\text{low}}) / \Delta z$ iterations.
Due to the approximately anti-symmetric phase response about the resonant point, the line search is conducted only on one side of $z_{\text{var}}^{0}$. The upper bound $z_{\text{var}}^{\text{up}}$ is obtained by symmetrically extending the left-sided range about $z_{\text{var}}^{0}$, subject to the maximum impedance constraint $z_{\text{var}}^{\max}$ (Line 14). Finally, the \ac{sc} feasible impedance set can be defined as $\mathcal{F}_{\text{sc}} = \{ z_{\text{var}} \mid z_{\text{var}}^{\text{low}} \leq z_{\text{var}} \leq z_{\text{var}}^{\text{up}} \}$.

\subsection{Impedance Range for Multi-Carrier (MC) Systems}
\begin{figure}[t]
    \centering
    \includegraphics[width=0.75\columnwidth]{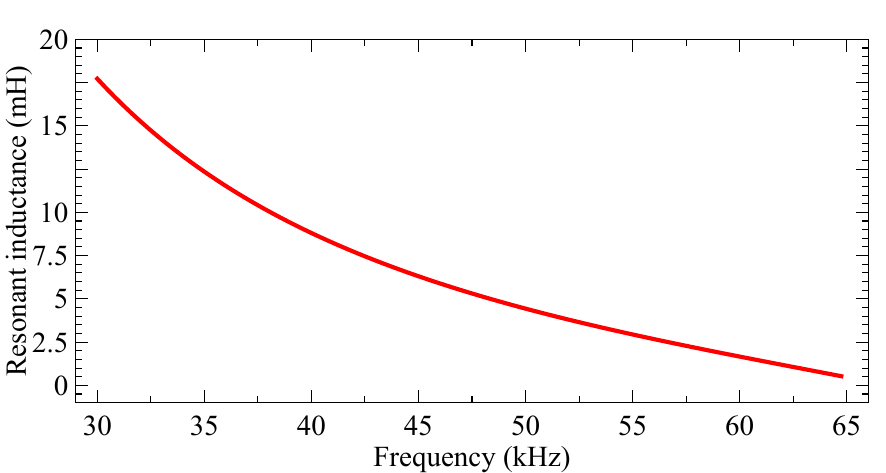}
    \caption{Frequency versus the imaginary component of the resonant impedance (i.e., inductance). All additional parameters are provided in \cref{tab:simulation_parameters}.}
    \label{fig:resonance_analysis}
\end{figure}

Extending the range determination to \ac{mc} scenarios requires identifying an impedance set $\mathcal{F}_{\text{mc}}$ that maintains high reflection efficiency across the entire operational bandwidth. 
As discussed in the preceding sections, maximum reflection efficiency is achieved when each \ac{uaris} element operates at or near resonance. Consequently, the impedance values must induce resonance within the \ac{mc}'s frequency range.
To this end, \eqref{eqn:resonant_inductance} can be applied to determine the resonant impedance corresponding to each subcarrier $k \in \{1, \dots, K\}$ operating at angular frequency $\omega_k$. 
The resulting frequency-impedance relationship, as shown in \cref{fig:resonance_analysis} for the frequency range $30\text{--}50~\text{kHz}$, can be observed to be continuous across the frequency range. Although \cref{alg:feasible_range_narrowband} could be applied to each subcarrier to determine a corresponding impedance range, the continuity of the frequency-impedance pairs (which is guaranteed if the numerator and denominator of \eqref{eqn:resonant_inductance} remain greater than zero)\footnote{In practical \ac{uaris} implementations, the physical mass and compliance of the transducer are strictly positive constants. As a result, the inequalities $1 - \omega^2 C_n^E M_{\text{eq}} > 0$ and $N_{\text{em}}^2 C_n^E + C_0(1 - \omega^2 C_n^E M_{\text{eq}}) > 0$ hold throughout typical underwater acoustic frequency ranges.} implies overlaps among these ranges. 
As an illustrative example, a subcarrier with a center frequency of $50~\text{kHz}$ may return an impedance range of $2\text{--}8~\text{mH}$, whereas a center frequency of $51~\text{kHz}$ may return $1\text{--}7~\text{mH}$. Notably, both ranges include $2\text{--}7~\text{mH}$. In this example, the impedance range for the \ac{mc} system would be $1\text{--}8~\text{mH}$.
As a result, instead of executing \cref{alg:feasible_range_narrowband} on each subcarrier, it is sufficient to apply it only on the lowest ($\omega_1$) and highest ($\omega_K$) subcarrier frequencies of the \ac{mc}'s range, as shown in \cref{alg:feasible_range_multicarrier}. The minimum and maximum impedance values obtained at these boundary endpoints naturally enclose the feasible impedance ranges for all intermediate subcarriers.
\begin{algorithm}[t]
\caption{Resonance-based impedance range determination for \ac{uaris} in a \ac{mc} scenario.}
\label{alg:feasible_range_multicarrier}
\begin{algorithmic}[1]
\REQUIRE $K$ subcarrier angular frequencies, impedance limits 
$\{z_{\text{var}}^{\min}, z_{\text{var}}^{\max}\}$, phase tolerance $\epsilon$, step size $\Delta z$;
\ENSURE \ac{mc} impedance set $\mathcal{F}_{\text{mc}}$;

\STATE \textbf{Select lowest and highest subcarrier angular frequencies} $\Omega = \{\omega_1, \omega_K\}$;

\FOR{each $\omega \in \Omega$}
    \STATE Apply \cref{alg:feasible_range_narrowband} with angular frequency $\omega$;
    \STATE Obtain \ac{sc} impedance bounds $\bigl[z_{\text{var}}^{\text{low}}(\omega),\, z_{\text{var}}^{\text{up}}(\omega)\bigr]$;
\ENDFOR

\STATE \textbf{Compute \ac{mc} bounds:}
\STATE $z_{\text{var}}^{\text{low}} \gets \min_{\omega \in \Omega} z_{\text{var}}^{\text{low}}(\omega)$;
\STATE $z_{\text{var}}^{\text{up}} \gets \max_{\omega \in \Omega} z_{\text{var}}^{\text{up}}(\omega)$;

\STATE \textbf{return} $\mathcal{F}_{\text{mc}} = [z_{\text{var}}^{\text{low}}, z_{\text{var}}^{\text{up}}]$;
\end{algorithmic}
\end{algorithm}

\subsection{Complexity Analysis of Range Determination} 
The computational complexity of \cref{alg:feasible_range_narrowband} is dominated by the line search. As previously shown, this search requires at most $S$ iterations for a fixed step size $\Delta z$, leading to a linear complexity of $\mathcal{O}(S)$. Since \cref{alg:feasible_range_multicarrier} performs the same line search independently at the two boundary frequencies, $\omega_1$ and $\omega_K$, its total complexity is $\mathcal{O}(2S)$, which asymptotically simplifies to $\mathcal{O}(S)$. Therefore, the computation of the feasible impedance range $\mathcal{F}$ incurs a marginal linear pre-computation cost.


\begin{figure}[t]
\centering
\includegraphics[width=0.75\columnwidth]{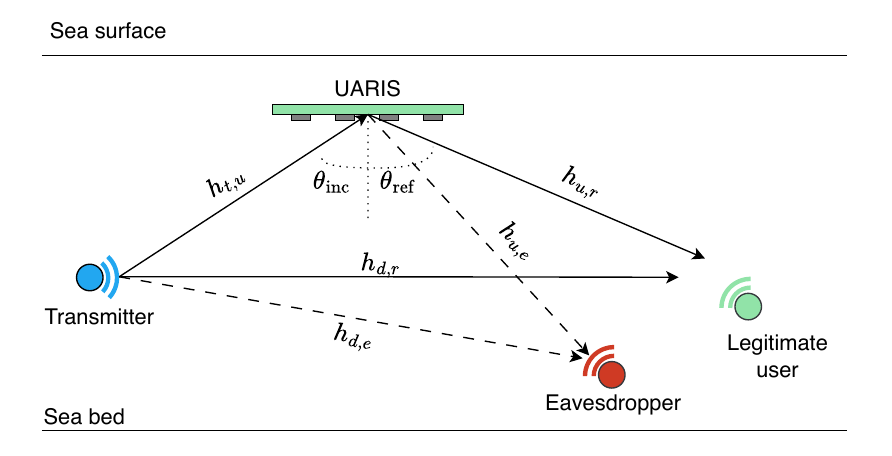}
\caption{System model.}
\label{fig:system_model}
\end{figure}

\section{Case Studies: Data and Secrecy Rate Maximization of \ac{uaris} Systems}
\label{sec:case_study}
This section investigates the data rate and secrecy rate performance of the \ac{uaris}-assisted \ac{uac} system depicted in \cref{fig:system_model}. The system comprises a single transmitter, a legitimate receiver, an eavesdropper, and a deployed \ac{uaris} arranged as an $M \times N$ matrix of independently controllable reflective elements. 
We assume the transmitter has perfect channel state information for all links and that the proposed optimization algorithms run on the \ac{uaris} controller.
To enable an analysis applicable to both \ac{sc} and \ac{mc} scenarios, the total available bandwidth $B$ is divided into $K$ orthogonal subcarriers, where the case $K = 1$ corresponds to the \ac{sc} scenario. The $K$ subcarriers are uniformly spaced over the interval $[f_c - B/2,\, f_c + B/2]$, each occupying a sub-bandwidth of $\Delta f = B/K$. The center frequency of the $k$-th subcarrier is
\begin{equation}
    f_k = f_c - \frac{B}{2} + \left(k - \frac{1}{2}\right) \Delta f, \quad k = 1, \dots, K,
\end{equation}
and the corresponding angular frequency is $\omega_k = 2\pi f_k$.
The acoustic signals received at both the legitimate receiver and the eavesdropper are modeled as the superposition of the contributions arriving via the direct propagation link and the link through the \ac{uaris}. The incident acoustic waves impinge on the \ac{uaris} with an incidence angle $\theta_{\text{inc}}$ and are redirected toward the corresponding receiving nodes with a reflection angle $\theta_{\text{ref}}$. The empirical direct-link channel coefficients of the $k$-th subcarrier are denoted by $h_{d,r,k}$ and $h_{d,e,k}$ for the legitimate receiver and the eavesdropper, respectively. The analytical \ac{uaris}-assisted channel coefficients are modeled in accordance with~\cite{wangDesigningAcousticReconfigurable2023}. Specifically, the channel from the transmitter to the $(m,n)$-th \ac{uaris} element on the $k$-th subcarrier is given by
\begin{equation}
    h_{t,u,k}^{m,n} = \frac{\cos(\theta_{\text{inc}})}{r_{t,u}}\, e^{j\phi_{t}^{m,n}(\omega_k)},
\end{equation}
where $r_{t,u}$ is the transmitter-to-\ac{uaris} distance and $\phi_{t}^{m,n}(\omega_k)$ is the phase accumulated along the propagation path from the transmitter to the $(m,n)$-th element at angular frequency $\omega_k$. The channel from the $(m,n)$-th element to the legitimate receiver is
\begin{equation}
    h_{u,r,k}^{m,n} = \frac{2\, J_1\!\bigl(\beta_k a_p \sin(\theta_{\text{ref}})\bigr)}{\beta_k a_p \sin(\theta_{\text{ref}})\, r_{u,r}}\, e^{j\phi_{u,r}^{m,n}(\omega_k)},
\end{equation}
where $r_{u,r}$ is the \ac{uaris}-to-receiver distance, and $\phi_{u,r}^{m,n}(\omega_k)$ is the accumulated propagation phase from the $(m,n)$-th element to the receiver. The eavesdropper channel $h_{u,e,k}^{m,n}$ follows an analogous expression with the \ac{uaris}-to-eavesdropper distance $r_{u,e}$ and the corresponding reflection angle and propagation phase.

The eavesdropper may be regarded as a non-cooperative entity within the system. Hence, its channel can only be inferred from location-based predictions or leakage-based observations~\cite{chengArtificialNoiseAidedAntiEavedroppingDesign2025}. By adopting a statistical \ac{csi} error model analogous to~\cite{rihanRobustRISAssistedMIMO2023,aquilinaPerformanceAnalysisIA2015}, the direct and \ac{uaris}-to-eavesdropper channels are modeled as
\begin{equation}
    \label{eq:imperfect_csi_model}
    \hat{h}_{d,e,k} = h_{d,e,k} + \tilde{e}_{d,e,k},
\end{equation}
\begin{equation}
    \label{eq:imperfect_csi_model2}
    \hat{h}_{u,e,k}^{m,n} = h_{u,e,k}^{m,n} + \tilde{e}_{u,e,k}^{m,n},
\end{equation}
where $h_{d,e,k}$ and $h_{u,e,k}^{m,n}$ denote the true (i.e. unknown) eavesdropper channels, $\hat{h}_{d,e,k}$ and $\hat{h}_{u,e,k}^{m,n}$ denote the corresponding estimates available at the \ac{uaris} controller, and $\tilde{e}_{d,e,k} \sim \mathcal{CN}\!\bigl(0,\, \delta_d^{2}\,|h_{d,e,k}|^{2}\bigr)$ and $\tilde{e}_{u,e,k}^{m,n} \sim \mathcal{CN}\!\bigl(0,\, \delta_u^{2}\,|h_{u,e,k}^{m,n}|^{2}\bigr)$ are zero-mean complex Gaussian estimation errors. The parameters $\delta_d, \delta_u \in [0,1]$ are uncertainty levels determining the accuracy of the eavesdropper's \ac{csi} on the direct and \ac{uaris}-assisted links, respectively. The case $\delta_d = \delta_u = 0$ corresponds to a perfect eavesdropper \ac{csi}. All other channels are assumed to be known at the \ac{uaris} controller, since the legitimate receiver can cooperate with the transmitter via pilot-based channel signaling.

We investigate two optimization problems: maximizing the data rate and maximizing the secrecy rate, respectively. The data rate maximization problem is formulated to characterize the performance of the \ac{uaris}-assisted link by optimizing the \ac{uaris} exclusively to achieve constructive signal combination at the legitimate receiver. Conversely, the secrecy rate maximization problem is formulated to guarantee information-theoretic security in vulnerable underwater settings, where the \ac{uaris} parameters must be jointly optimized to strengthen the legitimate channel while simultaneously suppressing the signal power observed by the eavesdropper.

\subsection{Data Rate Maximization}
We first consider the data rate maximization problem, which restricts the communication analysis to the transmitter and the legitimate user. The received \ac{snr} at the legitimate receiver for the $k$-th subcarrier, operating at angular frequency $\omega_k$, is given by~\cite{wangDesigningAcousticReconfigurable2023}
\begin{equation}
    \text{\ac{snr}}_{r,k} = \frac{ p_{t,k} \left| h_{d,r,k} + \sum_{m,n} h_{u,r,k}^{m,n} \Gamma_{\alpha} (z_{\text{var}}^{m,n}, \omega_k) h_{t,u,k}^{m,n} \right|^{2}} {\sigma_u^{2} \sum_{m,n} \left| h_{u,r,k}^{m,n} \Gamma_{\alpha} (z_{\text{var}}^{m,n}, \omega_k) \right|^{2} + \sigma_{r}^{2}},
\end{equation}
where $p_{t,k}$ denotes the transmit power allocated to the $k$-th subcarrier such that \(\sum_{k=1}^{K} p_{t,k} = P_t\), with \(P_t\) denoting the transmitter power. 
It is worth noting that the total available system power, \(P_{\text{Total}}\), is shared between the transmitter and the \ac{uaris}. The power allocated to the transmitter is given by $P_t = \mu P_{\text{Total}}$, where $\mu$ is the power split ratio. The noise variances at the active \ac{uaris} elements and the receiver are denoted by $\sigma_u^2$ and $\sigma_r^2$, respectively. Assuming a uniform noise power spectral density $n_0$, the noise variances are given by $\sigma_u^2 = \sigma_r^2 = n_0 B / K$~\cite{wangDesigningAcousticReconfigurable2023}.
Consequently, the maximum achievable sum data rate over all $K$ subcarriers is obtained by optimally configuring the impedance matrix $\mathbf{Z}_{\text{var}}$. Hence, the data rate maximization problem can be defined as
\begin{subequations}\label{eq:sumrate_problem}
\begin{align}
\textbf{P1: } \max_{\mathbf{Z}_{\text{var}}} \quad 
& \sum_{k=1}^{K} \log_2 (1 + \text{\ac{snr}}_{r,k} ) \label{eq:sumrate_obj} \\
\text{s.t.}\quad 
& z_{\text{var}}^{m,n} \in \mathcal{F}, \quad \forall m,n,
\label{eq:sumrate_constraint}
\end{align}
\end{subequations}
where the constraint ensures that the impedance of each element is strictly confined within the predetermined reduced feasible set $\mathcal{F}$.

\subsection{Secrecy Rate Maximization}
Next, we investigate a secrecy rate maximization problem. To assess the physical-layer security of the system, we account for the signal intercepted by the eavesdropper. The \ac{snr} at the eavesdropper on the $k$-th subcarrier, denoted by $\text{\ac{snr}}_{e,k}$, is defined in an analogous manner to that of the legitimate receiver as
\begin{equation}
    \text{\ac{snr}}_{e,k} = \frac{ p_{t,k} \left| \hat{h}_{d,e,k} + \sum_{m,n} \hat{h}_{u,e,k}^{m,n} \Gamma_{\alpha} (z_{\text{var}}^{m,n}, \omega_k) h_{t,u,k}^{m,n} \right|^{2}} {\sigma_u^{2} \sum_{m,n} \left| \hat{h}_{u,e,k}^{m,n} \Gamma_{\alpha} (z_{\text{var}}^{m,n}, \omega_k) \right|^{2} + \sigma_{e}^{2}},
\end{equation}
where $\sigma_e^2 = n_0 B / K$ represents the noise variance at the eavesdropper.
The secrecy rate is defined as the difference between the data rate of the legitimate receiver and that of the eavesdropper. Since the secrecy capacity is non-negative~\cite{maraqaMaxMinSecrecy2025}, we employ $[x]^+ = \max(0, x)$ to enforce this constraint within the objective function. Accordingly, the secrecy rate maximization problem can be formulated as
\begin{subequations}\label{eq:secrate_problem}
\begin{align}
\textbf{P2: } \max_{\mathbf{Z}_{\text{var}}} \quad 
& \sum_{k=1}^{K} \left[ \log_2 (1 + \text{\ac{snr}}_{r,k}) - \log_2 (1 + \text{\ac{snr}}_{e,k}) \right]^+ \label{eq:secrate_obj} \\
\text{s.t.}\quad 
& \eqref{eq:sumrate_constraint}.
\label{eq:secrate_constraint} 
\end{align}
\end{subequations}

\subsection{Solution Methodology}
\label{sec:solution_methodology}
Due to the non-convexity and the high-dimensional continuous search space of problems \textbf{P1} and \textbf{P2}, we adopt the \ac{pso} algorithm~\cite{panParticleSwarmOptimizer2025} to solve these problems.
In this algorithm, a swarm comprising \(N_p\) particles is considered, where each particle \(i\) represents a candidate complex-valued impedance matrix of dimensions \(M \times N\), denoted by \(\mathbf{Z}_i \in \mathbb{C}^{M \times N}\). As the real part of the impedance is constrained to a fixed resistance $R$, the optimization updates are restricted solely to the imaginary components of the matrix entries.
The algorithm is initialized (Lines 1--3) by generating an initial population, where the position matrix $\mathbf{Z}_i(0)$ of each particle is populated with entries independently sampled from the prescribed feasible set $\mathcal{F}$. The corresponding velocity matrices $\mathbf{V}_i(0)$ are then initialized to zero. Afterward, the initial fitness of each particle is evaluated according to \eqref{eq:sumrate_obj} or \eqref{eq:secrate_obj}, and the corresponding personal best positions $\mathbf{X}_i$ for each particle, as well as the global best position $\mathbf{G}$ over the entire swarm, are recorded.

During the iterative optimization phase (Lines 4--12), at iteration index $\iota$, the particles traverse the search space by updating their velocity and position variables. In particular, the velocity matrix $\mathbf{V}_i$ associated with the $i$-th particle is updated as a weighted combination of its previous velocity (inertial component), an individual (cognitive) attraction toward its own best-known position, and a collective (social) attraction toward the globally best-known position. The velocity is updated as
\begin{equation}
    \label{eqn:velocity_update}
    \mathbf{V}_i(\iota+1) = \eta \mathbf{V}_i(\iota) + c_1 r_1 \bigl(\mathbf{X}_i - \mathbf{Z}_i(\iota)\bigr) + c_2 r_2 \bigl(\mathbf{G} - \mathbf{Z}_i(\iota)\bigr),
\end{equation}
where $\eta$ denotes the inertia weight, $c_1$ and $c_2$ represent the cognitive and social acceleration coefficients, respectively, and $r_1, r_2 \sim \mathcal{U}(0,1)$ are independent random variables drawn from a uniform distribution on the interval $(0,1)$. The imaginary components of the position matrix $\mathbf{Z}_i$ are updated according to
\begin{equation}
    \label{eqn:position_update}
    \mathbf{Z}_i(\iota+1) = \mathbf{Z}_i(\iota) + \mathbf{V}_i(\iota+1).
\end{equation}

To ensure that the elements of the updated candidate solutions satisfy the imposed constraints, any matrix entry whose updated imaginary component lies outside the feasible range of the reduced impedance space is projected back onto the feasible set $\mathcal{F}$ according to
\begin{equation}
\label{eqn:projection_operator}
\text{Im}(z_{\text{var}}) \leftarrow
\begin{cases}
z_{\text{var}}^{\max}, & \text{if } \text{Im}(z_{\text{var}}) > z_{\text{var}}^{\max}, \\[2pt]
z_{\text{var}}^{\min}, & \text{if } \text{Im}(z_{\text{var}}) < z_{\text{var}}^{\min}, \\[2pt]
\text{Im}(z_{\text{var}}), &  \text{otherwise},
\end{cases}
\end{equation}
 where $z_{\text{var}}^{\min}$ and $z_{\text{var}}^{\max}$ denote the lower and upper bounds of the feasible range $\mathcal{F}$, respectively. Following the enforcement of feasibility, the fitness value of each particle is recomputed, and the personal as well as global best matrices are updated accordingly. This iterative procedure is repeated until an early-stopping convergence criterion or the maximum iteration, $T_{\text{max}}$, is reached. Let $f_{\text{best}}(\iota)$ denote the objective value of the globally best particle at iteration $\iota$, and let $\epsilon_{\text{es}}$ and $T_{\text{es}}$ denote the early-stopping tolerance and patience window, respectively. The parameter $\epsilon_{\text{es}}$ specifies the minimum change in the global-best objective value that is considered a meaningful improvement between two consecutive iterations, while $T_{\text{es}}$ specifies the maximum number of consecutive iterations during which improvements not exceeding $\epsilon_{\text{es}}$ are allowed before the algorithm is terminated. Using these quantities, we define the improvement measure and the associated steady-state counter as
\begin{equation}
\Delta f_{\text{best}}(\iota) = f_{\text{best}}(\iota) - f_{\text{best}}(\iota-1),
\end{equation}
\begin{equation}
\kappa(\iota) =
\begin{cases}
0, & \text{if } \Delta f_{\text{best}}(\iota) > \epsilon_{\text{es}}, \\
 \kappa(\iota-1) + 1, & \text{otherwise},
\end{cases}
\end{equation}%
with $\kappa(0)=0$. Thus, $\kappa(\iota)$ counts the number of successive iterations during which the improvement remains below the prescribed tolerance, and convergence occurs when this counter reaches $T_{\text{es}}$. 
While \ac{pso} does not provide a global optimality guarantee for non-convex problems, it is well-suited for this setting due to its ability to efficiently explore high-dimensional continuous search spaces~\cite{panParticleSwarmOptimizer2025}. Moreover, using a sufficiently large swarm size $N_p$ improves the likelihood of converging to a near-optimal solution, offering a practical balance between computational cost and solution quality.
\Cref{alg:pso_optimization} summarizes the proposed PSO-based algorithm.

\begin{algorithm}[t]
\caption{\ac{pso}-based \ac{uaris} Impedance Optimization.}
\label{alg:pso_optimization}
\begin{algorithmic}[1]
\REQUIRE $N_p, T_{\max}, T_{\text{es}}, \epsilon_{\text{es}}, \eta, c_1, c_2, \mathcal{F}$;
\ENSURE Optimized impedance matrix $\mathbf{Z}_{\text{var}}^{\star}$;
\STATE Initialize $\iota = 0$, $\kappa = 0$, $\mathbf{V}_i(0) = \mathbf{0}$, $\mathbf{Z}_i(0)$ and enforce feasibility of $\mathbf{Z}_i(0)$ via \eqref{eqn:projection_operator}$ ~\forall i \in \{1, \dots, N_p\}$;
\STATE Compute fitness $f_i(0)$ for each particle via \eqref{eq:sumrate_obj} or \eqref{eq:secrate_obj};
\STATE Set personal bests $\mathbf{X}_i = \mathbf{Z}_i(0)$ for each particle and set the global best, $\mathbf{G} = f_{\text{best}}(0)$, as the position of the particle with the highest fitness;
\WHILE{$\iota < T_{\max}$ \AND $\kappa < T_{\text{es}}$}
\FOR{$i = 1 : N_p$}
\STATE Obtain random coefficients $r_1, r_2 \sim \mathcal{U}(0,1)$;
\STATE Update $\mathbf{V}_i(\iota+1)$ via \eqref{eqn:velocity_update};
\STATE Update the imaginary components of $\mathbf{Z}_i(\iota+1)$ via \eqref{eqn:position_update};
\STATE Enforce feasibility of $\mathbf{Z}_i(\iota+1)$'s elements via \eqref{eqn:projection_operator};
\STATE Compute fitness $f_i(\iota+1)$ via \eqref{eq:sumrate_obj} or \eqref{eq:secrate_obj};
\STATE Update $\mathbf{X}_i = \mathbf{Z}_i(\iota+1)$ if $\mathbf{Z}_i(\iota+1)$ has higher fitness than $\mathbf{X}_i$;
\ENDFOR
\STATE Update $\mathbf{G} = f_{\text{best}}(\iota+1)$ as the position of the particle with the highest fitness;
\IF{$f_{\text{best}}(\iota+1) - f_{\text{best}}(\iota) \leq \epsilon_{\text{es}}$}
\STATE $\kappa = \kappa + 1$;
\ELSE
\STATE $\kappa = 0$;
\ENDIF
\STATE $\iota = \iota + 1$;
\ENDWHILE
\RETURN $\mathbf{G}$ as $\mathbf{Z}_{\text{var}}^{\star}$;
\end{algorithmic}
\end{algorithm}
\subsection{Computational Complexity Analysis}
The computational complexity of \cref{alg:pso_optimization} is described as follows:
\begin{itemize}
    \item Initialization phase (Lines 1--3): Initializing the position and velocity matrices for the swarm of size $N_p$, alongside computing the initial fitness values and establishing the personal and global bests, requires element-wise operations and objective evaluations. This incurs a computational cost of $\mathcal{O}(N_p MN)$.
    \item Swarm updates and feasibility enforcement (Lines 6--9): For a swarm of size $N_p$ and a \ac{uaris} comprising an $M \times N$ matrix of elements, updating the velocity and position matrices, along with enforcing the constraints, requires element-wise arithmetic operations. This scales as $\mathcal{O}(MN)$ per particle.
    \item Objective function evaluation (Line 10): The evaluation of data or secrecy rate objectives relies on summation operations that also scale linearly. Although the reflection coefficients in the \ac{snr} involve a series of algebraic operations, it is a closed-form scalar expression dependent only on the individual element's parameters. Thus, evaluating $\Gamma_{\alpha} (z_{\text{var}}, \omega)$ for a single element is $\mathcal{O}(1)$, yielding a cost of $\mathcal{O}(MN)$ to update the entire matrix. 
    \item Total complexity: Since both the matrix updates and the fitness evaluation within the loop grow linearly with the array dimensions, the per-iteration complexity is $\mathcal{O}(N_p MN)$. Therefore, the worst-case overall computational complexity of the \ac{pso}-based optimization is $\mathcal{O}(T_{\max} N_p MN)$. With the early-stopping criterion, the execution time is $\mathcal{O}(T_{\text{stop}} N_p MN)$, where $T_{\text{stop}} \leq T_{\max}$ denotes the realized stopping iteration.
\end{itemize}


\section{Simulation Results}
\label{sec:results_and_discussions}
This section evaluates the performance of the proposed impedance range determination algorithm and the \ac{pso}-based \ac{uaris}-impedance optimization for \ac{uac} systems through simulation results. The simulations first evaluate the \ac{sc} case to quantify the intrinsic gains of the proposed impedance range determination method. Also, \ac{mc} results are presented to investigate the impact of bandwidth on system performance.
The \ac{uac} channel has a depth of 200~m and is generated using the Bellhop ray-tracing tool~\cite{Patel_Bellhop-ARLPY-ECED6575_2020}. The transmitter, legitimate receiver, and eavesdropper are deployed at a depth of 50~m. The \ac{uaris}, consisting of a $10 \times 10$ array of controllable reflecting elements, is positioned at a distance of 10~m from the transmitter and 10~m below the sea surface. The legitimate receiver and eavesdropper are placed at a distance of 500~m and 600~m from the transmitter, respectively.
To ensure statistical reliability, each simulation point is averaged over 100 independent channel realizations. All additional simulation parameters are summarized in \cref{tab:simulation_parameters}.

To assess the effectiveness of the proposed impedance range determination, we consider the following benchmarks:
\begin{enumerate}
\item Direct channel: A baseline configuration where communication occurs directly between the transmitter and receiver without \ac{uaris} assistance.
\item Full impedance range: The \ac{uaris} is optimized over the broad physical bounds $z_{\text{var}}^{\min} \leq \text{Im}(z_{\text{var}}) \leq z_{\text{var}}^{\max}$. This range is consistent with existing acoustic applications~\cite{tianHybridImpedanceMatching2023,gouBroadbandImpedanceMatching2023}.
\end{enumerate}
Our proposed model, which uses \cref{alg:feasible_range_narrowband} to restrict the impedance from the full impedance range to a reduced and more promising range, is denoted as the ``reduced range'' in the results. This targeted impedance interval ensures that the \ac{uaris} elements operate in high-efficiency resonance regions while significantly reducing the size of the optimization search space. Since the per-iteration complexity of $\mathcal{O}(N_p MN)$ is identical regardless of the impedance range, the computational savings of the reduced range manifest through faster convergence, as quantified in the convergence analysis of Section~\ref{sec:sc_results}.

\begin{table}[t]
\centering
\caption{Simulation parameters~\cite{wangDesigningAcousticReconfigurable2023, shiFullPhaseRangeAcousticRIS2025}.}
\label{tab:simulation_parameters}
\begin{tabular}{l c}
\hline
\textbf{Parameter} & \textbf{Value} \\ \hline
Angular frequency ($\omega$) & $2\pi \times 50$ kHz \\
Fixed resistance ($R$) & $150~\Omega$ \\
$\text{Im} (z_{\text{var}}^{\min})$ & $j \omega \times 0.01$ \\
$\text{Im} (z_{\text{var}}^{\max})$ & $j \omega \times 100$ \\
Step size ($\Delta z$) & $j \omega \times 1$ \\
Phase tolerance ($\epsilon$) & $10^\circ$ \\
Mechanical compliance ($C_n^E$) & $1.974$ nF \\
Equivalent capacitance ($C_0$) & $73.764$ nF \\
Electromechanical turns ratio ($N_{\text{em}}$) & $0.5857$ \\
Head mass ($M_{\text{Head}}$) & $4.3\ \text{g}$ \\
Tail mass ($M_{\text{Tail}}$) & $7.9\ \text{g}$ \\
Water density ($\rho_w$) & $1023.6\ \text{kg/m}^3$ \\
Speed of sound in water ($c_w$) & $1480\ \text{m/s}$ \\
Diffraction constant ($D_a$) & $1$ \\
Piston radius ($a_p$) & $0.5\ \text{cm}$ \\ 
Inertial weight ($\eta$) & 0.4 \\
Cognitive coefficient ($c_1$) & 2.05 \\
Social coefficient ($c_2$) & 2.05 \\
Number of particles ($N_p$) & 100 \\
Maximum iterations ($T_{\max}$) & 1000 \\
Early-stopping patience ($T_{\text{es}}$) & 80 \\
Early-stopping tolerance ($\epsilon_{\text{es}}$) & $10^{-6}$ \\
Noise power spectrum density ($n_0$) & $57~\text{dB} $ \\
Power splitting ratio ($\mu$) & $0.5$ \\
\ac{uaris} dimensions ($M \times N$) & $10 \times 10$ \\
Total system power ($P_{\text{Total}}$) & $30~\text{dBm}$ \\
Number of subcarriers ($K$) & $256$ \\\hline
\end{tabular}
\end{table}

\subsection{Single Carrier (SC) Results}
\label{sec:sc_results}
\subsubsection{Data Rate Results}
\begin{figure}[t]
    \centering
    \includegraphics[width=0.75\columnwidth]{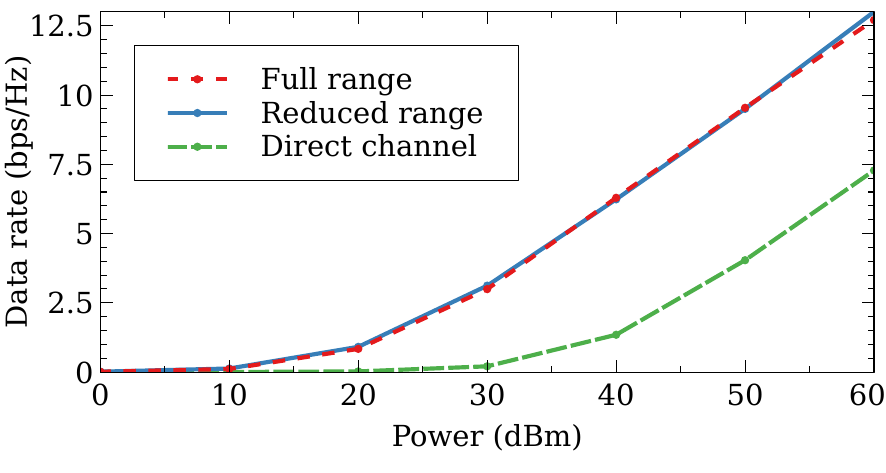}
    \caption{Data rate versus total system power $P_\text{Total}$.}
    \label{fig:sumrate}
\end{figure}

\Cref{fig:sumrate} illustrates the achievable data rate as $P_{\text{Total}}$ is varied.
The \ac{uaris}-assisted channels offer higher data rates than the direct channel. At 30~dBm, the reduced range achieves a data rate that is approximately 15 times that of the direct channel. This improvement is attributable to the \ac{uaris} amplifying the incident signal and providing beamforming gain.
Moreover, despite operating over a significantly smaller search space, the reduced range system achieves data rates that match or exceed those of the full range system. For example, at 30~dBm, the reduced range attains a data rate that is 4.2\% higher than the full range, demonstrating that concentrating the search within the resonance region does not sacrifice performance.

\begin{figure}[t]
    \centering
    \includegraphics[width=0.75\columnwidth]{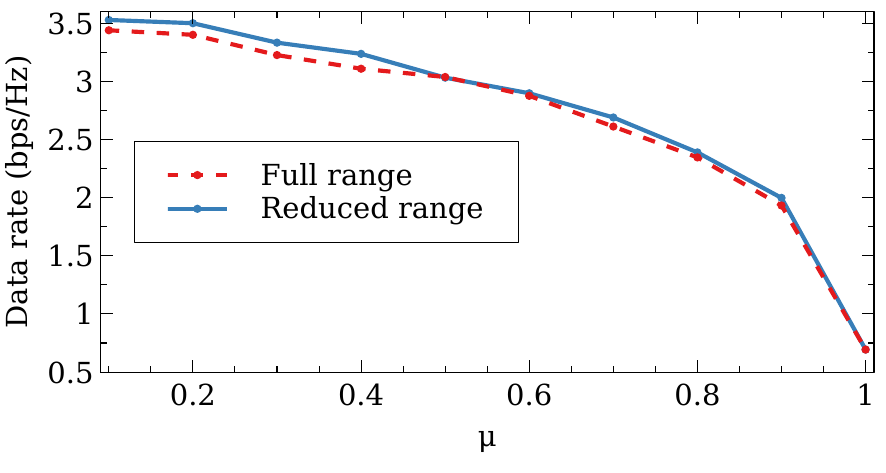}
    \caption{Data rate versus power split ratio $\mu$.}
    \label{fig:sumrate_mu}
\end{figure}

\Cref{fig:sumrate_mu} illustrates the achievable data rate as a function of the power split ratio $\mu$.
\label{sec:mu_sum}
The data rate decreases with $\mu$. This is because at low $\mu$, majority of the power is allocated to the \ac{uaris}, and the cascaded \ac{uaris} path dominates the direct link, yielding high data rates. As $\mu$ increases, more power is diverted to the transmitter, starving the active \ac{uaris} of the power that sustains both amplification and beamforming gain~\cite{wangDesigningAcousticReconfigurable2023}. When $\mu = 1$, no power is allocated to the \ac{uaris} and both impedance ranges converge to the direct channel capacity. Additionally, one can observe that the reduced impedance range matches or outperforms the full range across all $\mu$ values.

\begin{figure}[t]
    \centering
    \includegraphics[width=0.75\columnwidth]{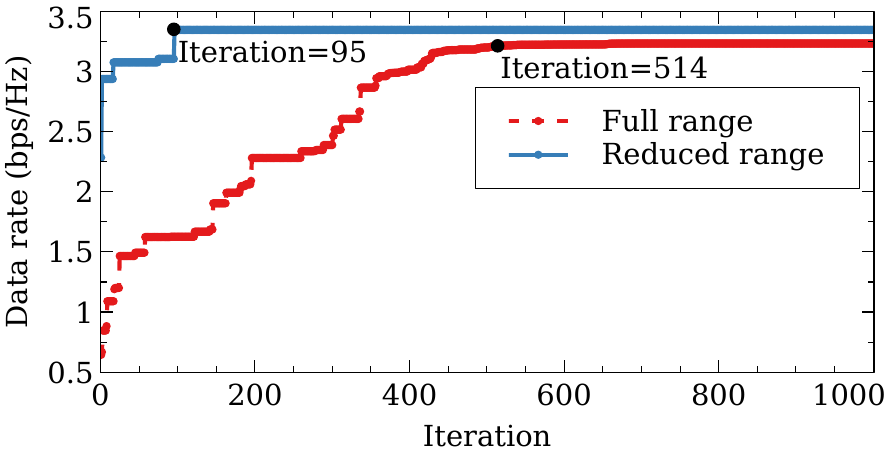}
    \caption{Data rate convergence curves.}
    \label{fig:sumrate_convergence}
\end{figure}

\Cref{fig:sumrate_convergence} depicts the data rate convergence behavior for the \ac{uaris} with full and reduced impedance ranges.
The reduced impedance range converges to higher objective values faster than the full impedance range since it searches in a reduced space. From the first iteration, the reduced range yields a higher objective value than the full range. This is because the reduced range constrains the search to the resonance region identified by \cref{alg:feasible_range_narrowband}, where even randomly initialized impedance values are near-resonant and produce favorable reflection coefficients. In contrast, random initialization over the full impedance range is more likely to place impedance values in non-resonant regions (see \cref{fig:refl_impedance_phase_ind}), where phase control is limited and beamforming is less effective, resulting in lower initial and intermediate fitness values.
The reduced range converges within 95 iterations, whereas the full range requires 514 iterations, yielding a 5.4 times reduction in the number of iterations needed to reach an equivalent performance.

\begin{figure}[t]
    \centering
    \includegraphics[width=0.75\columnwidth]{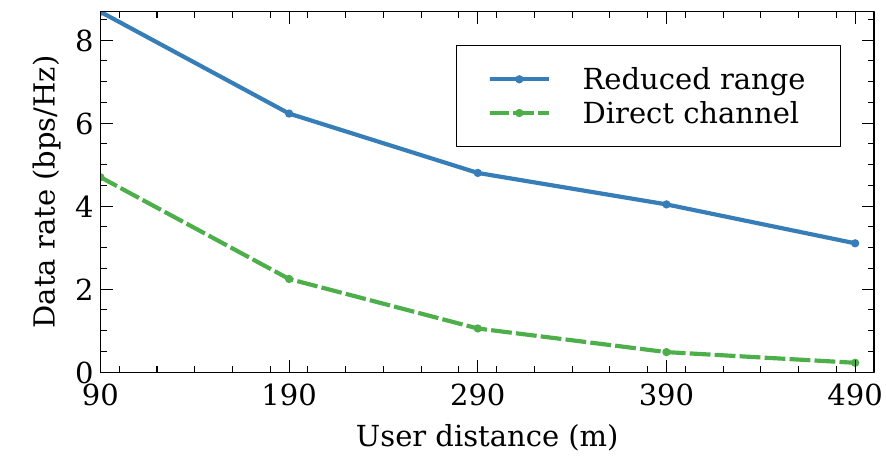}
    \caption{Data rate versus transmitter--receiver distance.}
    \label{fig:sumrate_distance}
\end{figure}

The impact of the legitimate user's distance on the data rate is illustrated in \cref{fig:sumrate_distance}. Only the reduced impedance range is shown alongside the direct channel, as the preceding results demonstrate that the reduced range achieves performance comparable to the full range while converging faster. As the user moves further from the transmitter, the data rate for all scenarios generally decreases. However, the \ac{uaris}-assisted channels consistently maintain higher data rates compared to the direct channel. For example, at a transmitter-receiver distance of 90~m, the reduced range achieves a data rate that is 84.8\% higher than the direct channel. This performance gap highlights the effectiveness of the \ac{uaris} in both enhancing data rates and extending the operational range of communication systems.

\begin{figure}[t]
    \centering
    \includegraphics[width=0.75\columnwidth]{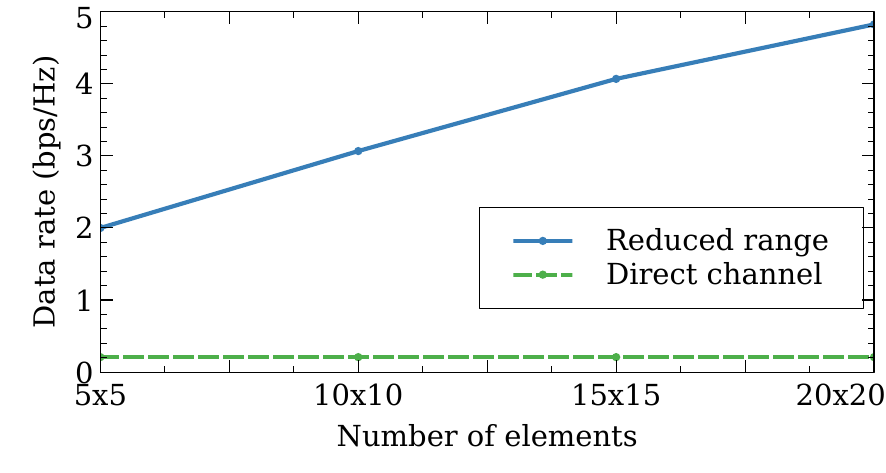}
    \caption{Data rate versus the number of \ac{uaris} elements.}
    \label{fig:sumrate_ris_scaling}
\end{figure}

\Cref{fig:sumrate_ris_scaling} depicts how data rate varies with the number of \ac{uaris} elements. For the simulated \ac{uaris} dimensions, data rates increase with the number of \ac{uaris} elements, exhibiting less improvement at larger array sizes.
\begin{figure}[t]
    \centering
    \includegraphics[width=0.75\columnwidth]{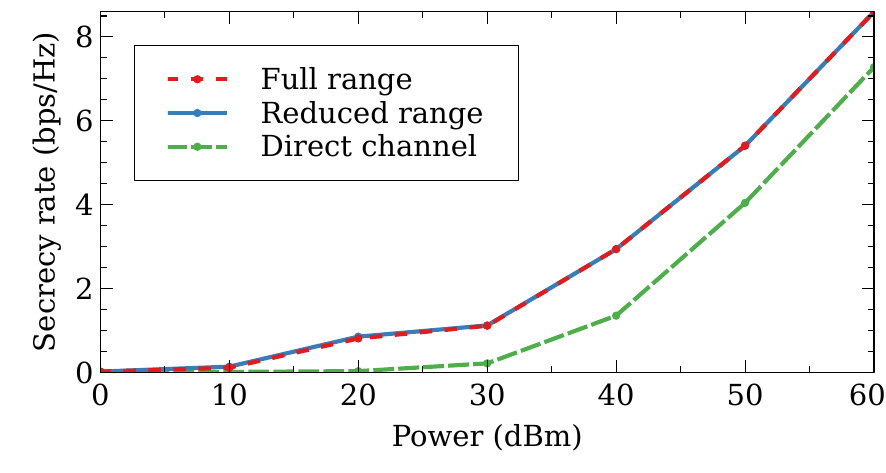}
        \caption{Secrecy rate versus total system power $P_\text{Total}$.}
        \label{fig:secrecy_rate}
\end{figure}

\subsubsection{Secrecy Rate Results}
\Cref{fig:secrecy_rate} illustrates the secrecy rate as $P_{\text{Total}}$ is varied. \ac{uaris}-assisted links generally achieve higher secrecy rates when compared to the direct channel. At 30~dBm, the reduced range yields a secrecy rate that is approximately five times larger than that of the direct channel while achieving comparable performance to the full range, with 0.7\% difference between the two.

\begin{figure}[t]
    \centering
    \includegraphics[width=0.75\columnwidth]{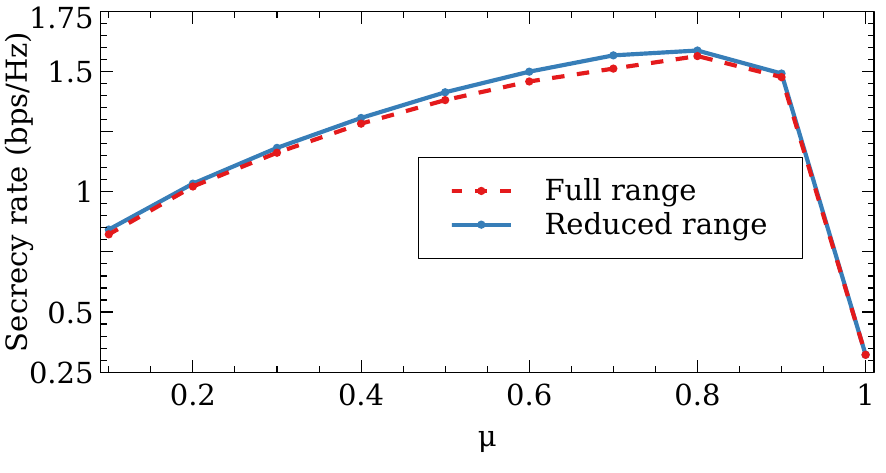}
        \caption{Secrecy rate versus power split ratio $\mu$.}
        \label{fig:secrecy_mu}
\end{figure}
\begin{figure}[!t]
    \centering
    \includegraphics[width=0.75\columnwidth]{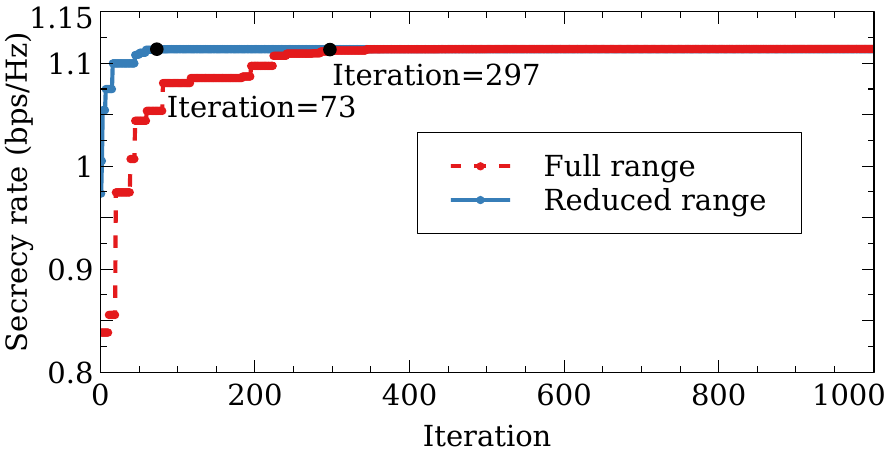}
        \caption{The secrecy rate convergence curves.}
        \label{fig:secrecy_rate_power_conv}
\end{figure}

\Cref{fig:secrecy_mu} shows the secrecy rate as a function of the power-splitting ratio $\mu$. The secrecy rate exhibits a concave dependence on $\mu$. This concave behavior arises because a good secrecy performance requires both a strong legitimate-user \ac{snr} and spatial discrimination against the eavesdropper. When $\mu$ is small, more power is allocated to the \ac{uaris}, which improves both the legitimate and eavesdropper channels nearly equally, limiting the secrecy rate gain. Conversely, as $\mu$ approaches unity, the \ac{uaris} is deprived of electrical power and can no longer steer a spatial null toward the eavesdropper. When $\mu = 1$, the secrecy rate for both impedance ranges converges to the direct channel secrecy rate. Additionally, similar to \cref{fig:sumrate_mu}, one can observe that the reduced range matches or outperforms the full range for all $\mu$.

\Cref{fig:secrecy_rate_power_conv} depicts the secrecy rate convergence for the \ac{uaris} with full and reduced impedance ranges.
For the secrecy rate, the reduced range converges to high objective values faster than the full range.
The reduced range converges within 73 iterations compared to 297 for the full range, yielding a $4.1$ times reduction.
\begin{figure}[t]
    \centering
    \includegraphics[width=0.75\columnwidth]{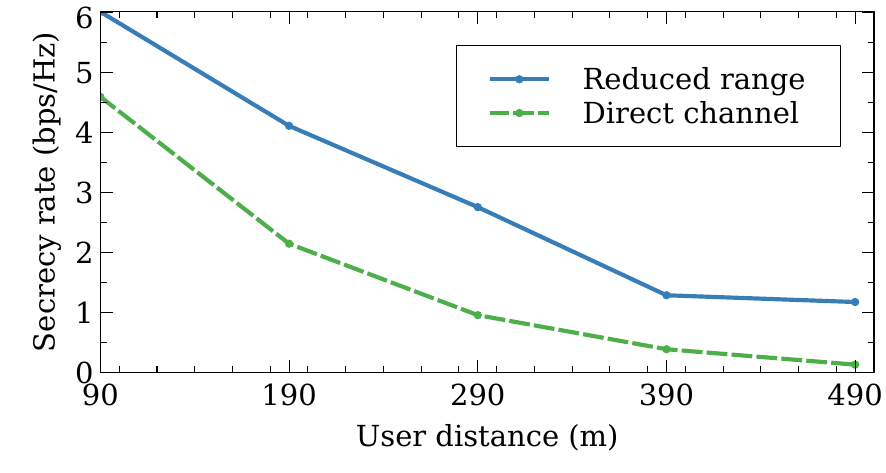}
        \caption{Secrecy rate versus transmitter--receiver distance for the direct channel and the \ac{uaris} with the reduced impedance range.}
        \label{fig:secrecy_distance}
\end{figure}
\begin{figure}[t]
    \centering
    \includegraphics[width=0.75\columnwidth]{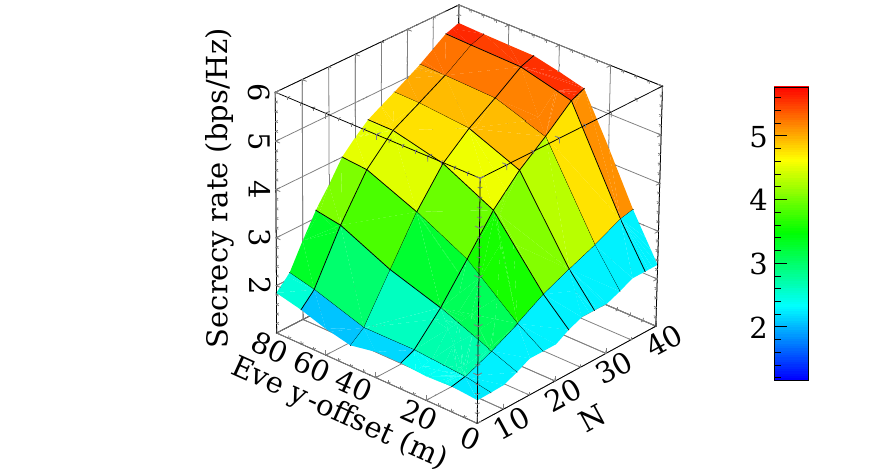}
        \caption{Secrecy rate as a joint function of the square \ac{uaris} dimension $(N \times N)$ and the eavesdropper y-offset $(y_{\text{eve}})$ from the transmitter--\ac{uaris}--user axis.}
        \label{fig:secrecy_eve_y_N}
\end{figure}
We can observe that the secrecy rate converges significantly faster than the data rate. This behavior arises because the secrecy rate depends on the difference between the legitimate user's and the eavesdropper's data rates. Once the \ac{uaris} configuration sufficiently favors the legitimate user while suppressing energy toward the eavesdropper, further improvements in data rate difference are minimal. Due to the limited phase range, further iterations do not provide the legitimate user a significant spatial advantage over the eavesdropper.

\Cref{fig:secrecy_distance} depicts the variation of the secrecy rate with respect to the legitimate user's distance. Similar to the data rate, the secrecy rate exhibits a downward trend as distance increases. Nonetheless, the \ac{uaris}-assisted channels have higher secrecy rates when compared to the direct channel. Specifically, at a distance of 490~m, the reduced range yields a secrecy rate that is approximately 9.5 times greater than the direct channel. This demonstrates the \ac{uaris}'s ability to maintain physical-layer security by focusing signal energy toward the legitimate user even in scenarios where the direct link's security is severely compromised.

\Cref{fig:secrecy_eve_y_N} depicts the secrecy rate as a joint function of the square \ac{uaris} size (rows and columns have $N$ elements each), and the eavesdropper's y-offset $(y_{\text{eve}})$ which varies the angular separation between the legitimate user and the eavesdropper. We vary $N$ from 10 to 40, and $y_{\text{eve}}$ from 0 to 80~m. When $y_{\text{eve}} = 0~\text{m}$, the eavesdropper is collinear with the transmitter-\ac{uaris}-legitimate user axis, whereas increasing $y_{\text{eve}}$ results in a greater angular separation as perceived from the \ac{uaris}. 
When the eavesdropper is collinear with the transmitter-\ac{uaris}-user axis ($y_{\text{eve}} = 0~\text{m}$), the secrecy rate remains relatively constant over all considered \ac{uaris} sizes. This behavior reflects geometric constraints rather than hardware limitations or algorithmic convergence issues. Specifically, any reflection that focuses acoustic energy on the legitimate user simultaneously helps the collinear eavesdropper, such that adding more \ac{uaris} elements improves both legitimate user and eavesdropper channels by approximately the same factor and thus leaves their difference, and consequently the secrecy rate, relatively constant.
In contrast, once the eavesdropper is angularly separated from the legitimate user, increasing the number of elements yields an increase in secrecy performance.

\subsection{Multicarrier (MC) Results}
\subsubsection{Data Rate}
\begin{figure}[t]
    \centering
    \includegraphics[width=0.75\columnwidth]{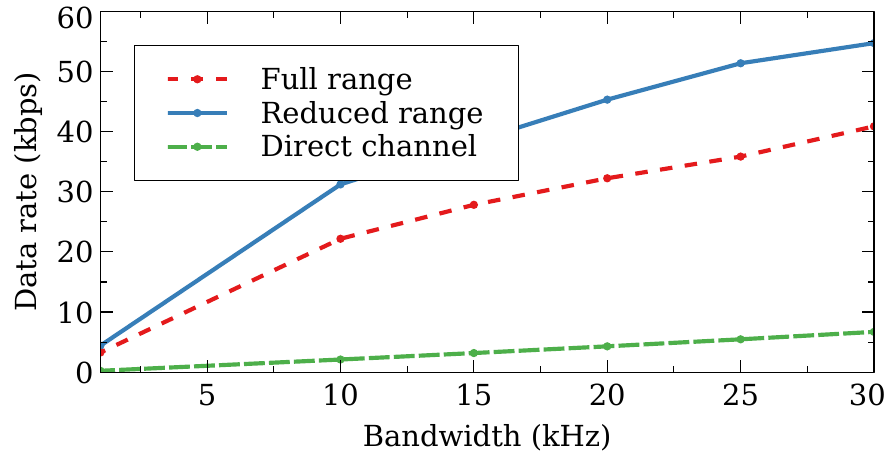}
    \caption{Data rate versus \ac{mc} bandwidth for the direct channel and the \ac{uaris} with the full and reduced impedance ranges.}
    \label{fig:sumrate_bw}
\end{figure}

To evaluate the performance of the proposed impedance range determination in \ac{mc} scenarios, we vary the total bandwidth from 256~Hz to 30~kHz using $K = 256$ subcarriers while maintaining the system power at 30~dBm with 100~\ac{uaris} elements.
\Cref{fig:sumrate_bw} illustrates the achievable data rate versus the \ac{mc} bandwidth. The data rate increases with bandwidth for all channels. Specifically, from 256~Hz to 30~kHz, the data rate of the reduced range \ac{uaris}-assisted channel increases from 1.14 to 54.79~kbps, that of the full range \ac{uaris}-assisted channel increases from 0.84 to 40.92~kbps, and that of the direct channel increases from 0.053 to 6.69~kbps. The reduced range consistently outperforms the full range by approximately 34\% across all evaluated bandwidths. This gap is notably larger than the 4.2\% difference observed in the \ac{sc} case.
All \ac{uaris}-assisted channels maintain a higher performance than the direct channel across all evaluated bandwidths, demonstrating that the resonance-based impedance range determination proposed in \cref{alg:feasible_range_multicarrier} remains effective in \ac{mc} scenarios.
\begin{figure}[t]
    \centering
    \includegraphics[width=0.75\columnwidth]{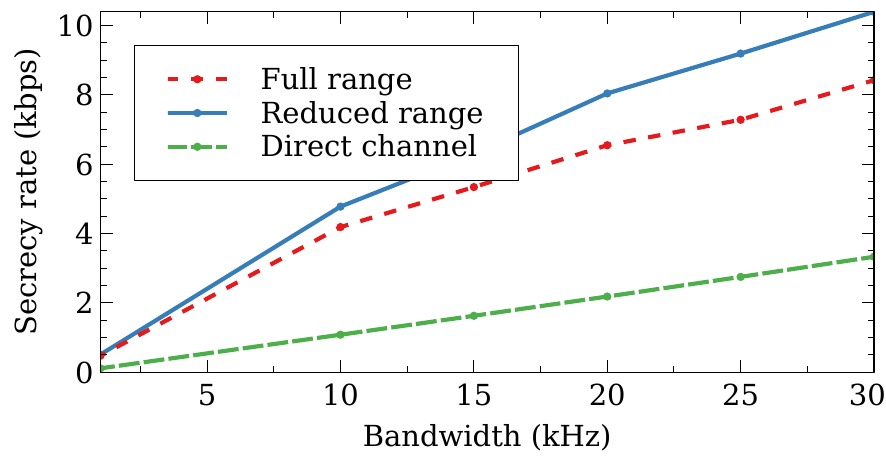}
    \caption{Secrecy rate versus \ac{mc} bandwidth for the direct channel and the \ac{uaris} with the full and reduced impedance ranges.}
    \label{fig:secrecy_rate_bw}
\end{figure}
\subsubsection{Secrecy Rate}
\Cref{fig:secrecy_rate_bw} shows the secrecy rate performance for the \ac{mc} scenario. Similar to the data rate, the secrecy rate increases with bandwidth for all channels. The secrecy rate of the reduced range increases from 0.129 to 10.40~kbps, that of the full range increases from 0.120 to 8.42~kbps, and that of the direct channel increases from 0.027 to 3.33~kbps for the considered bandwidth range. The percentage gains of the reduced range over the full range increase from approximately 7\% at 256~Hz to 23\% at 30~kHz, which is larger than the 0.7\% difference observed in the \ac{sc} case.
The \ac{uaris}-assisted channels maintain higher secrecy rates across the entire bandwidth range, confirming that the reduced range remains effective in \ac{mc} deployments.

\begin{figure}[t]
    \centering
    \includegraphics[width=0.75\columnwidth]{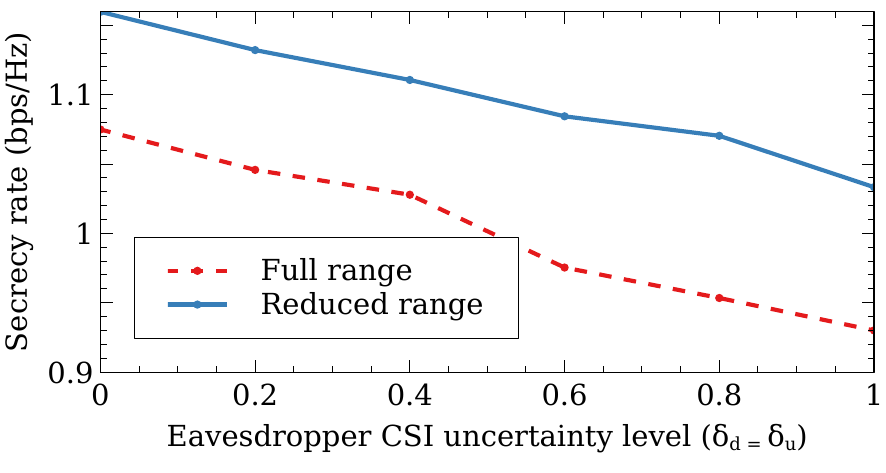}
    \caption{Secrecy rate versus the eavesdropper \ac{csi} uncertainty level $(\delta_d = \delta_u)$ for the full and reduced impedance ranges.}
    \label{fig:sec_csi_mc}
\end{figure}

\label{sec:imperfect_csi_mc}
\Cref{fig:sec_csi_mc} depicts the secrecy rate as a function of the eavesdropper \ac{csi} uncertainty level $\delta_d = \delta_u$. As $\delta_d$ and $\delta_u$ increase, the secrecy rate of both impedance ranges decreases. The reduced range consistently outperforms the full range across all uncertainty levels and degrades more gradually. This is because each element's single impedance must serve all $K$ subcarriers simultaneously. By constraining the impedance to the resonance region, the reduced range maintains reflection coefficients whose magnitude and phase are more stable across frequency. The full range counterpart suffers compounded degradation from both \ac{csi} uncertainty and frequency-dependent phase mismatch across subcarriers. Consequently, the reduced range provides inherent robustness to \ac{csi} errors in wideband \ac{mc} deployments.


\section{Challenges and Future Research Directions in \ac{uaris}}
\label{sec:open_research}
Despite recent progress, \ac{uaris}-assisted underwater communication systems face several challenges that must be addressed. This section highlights these challenges and outlines promising research directions, grouped into hardware-centric directions which focus on the implementation of \ac{uaris} elements, and system-centric directions which focus on the \ac{uaris}-assisted communication system.

\subsection{Hardware-Centric Directions}

\subsubsection{Wideband Element Design}
\label{sec:open_wideband_element}
Piezoelectric transducers are employed in \ac{uaris} design. They typically have a narrow operational bandwidth~\cite{abdullahDesignWidebandTonpilz2021}. Consequently, applications requiring higher bandwidth would suffer performance degradation. Therefore, increasing an element's bandwidth for \ac{uaris} applications remains an open design challenge.

\subsubsection{Hardware Stability}
\label{sec:open_stability}
An active \ac{uaris} element could experience instability due to feedback from its output and neighboring elements. This instability prevents efficient reflection of acoustic signals. Future work can explore adaptive feedback cancellation techniques to resolve these challenges~\cite{kuoApplicationsAdaptiveFeedback2003}.

\subsubsection{Simultaneously Transmitting and Reflecting Surfaces}
\label{sec:open_star_uaris}
A \ac{uaris} has $180^\circ$ spatial coverage. The \ac{star}-\ac{ris} paradigm enables $360^\circ$ spatial coverage, and future work can consider the design of \ac{uaris} elements that support transmission and reflection simultaneously to enable \ac{star}-\ac{uaris} functionality.

\subsubsection{Noise Amplification}
\label{sec:open_noise_amplification}
An active \ac{uaris} element picks up ambient ocean noise, which is then amplified along with the desired signal and re-radiated. This amplified noise may degrade the receiver's ability to detect the desired acoustic signal~\cite{zhangDesignAnalysisMEMS2025}.
Future work may investigate amplifier designs that reduce or mitigate the amplification of noise.

\subsection{System-Centric Directions}

\subsubsection{Multi-\ac{uaris} Deployment}
\label{sec:open_multi_uaris}
Large underwater \ac{uaris}-assisted communication applications or deployments may not be sufficiently served by a single \ac{uaris}. Future research directions include cooperative \ac{uaris} networks, where multiple \ac{uaris} are deployed to enhance coverage. 

\subsubsection{Shared \ac{uaris} Paradigm}
\label{sec:open_shared_uaris}
In dense underwater acoustic network deployments, multiple independent acoustic networks may operate in the same region, making a dedicated \ac{uaris} per operator not suitable.
A possible research direction is to develop a shared \ac{uaris} paradigm where the \ac{uaris} serves multiple networks simultaneously~\cite{hashidaSharingIntelligentReflecting2025}. Furthermore, optimizing \acp{uaris} in such networks needs to be carefully done. Future research can explore the design of scalable machine learning approaches to control the \ac{uaris} in such deployments.

\subsubsection{Integrated Sensing and Communication}
\label{sec:open_mobility_sensing}
The \ac{uaris} element is bidirectional, enabling signal detection and transmission. This can be leveraged for \ac{isac} applications~\cite{yeIntegratedSensingCommunication2026,duanMACProtocolISAC2026,jehangirISACEnabledUnderwaterIoT2024}. Future research can explore the integration of \ac{isac} techniques with \acp{uaris}.

\subsubsection{Mobility-Aware \ac{uaris} Reconfiguration}
\label{sec:open_dynamic_uaris}
In real underwater scenarios, the \ac{uaris} will be subject to motion caused by surface waves and other underwater factors. Future work could investigate low-complexity adaptive algorithms that can dynamically reconfigure the \ac{uaris} in real time, in response to this movement~\cite{hibiAngleDistanceSeparated2026}.


\section{Conclusion}
\label{sec:conclusion}
In this paper, we provided a tutorial study to bridge the gap between practical \ac{uaris} design and communication systems optimization. We first discussed the \ac{uaris} element and possible mechanisms to convert between the electrical and acoustic signals. We then presented different phase control types in addition to the equivalent-circuit model, reflection coefficient, amplification factor, and power consumption of the \ac{uaris} element. We then examined noise sources in \ac{uaris}-assisted communication, hardware stability of the \ac{uaris} element, acoustic channel models, and deployment considerations. By leveraging the transducer's resonance behavior, we proposed an approach to identify an optimal impedance range that maintains high reflection efficiency while significantly reducing the search space. We formulated data rate and secrecy rate maximization problems for \ac{uaris}-assisted systems and proposed a \ac{pso}-based solution approach.
Numerical results showed that \ac{uaris}-assisted channels consistently outperform the direct channel. In the \ac{sc} case, the reduced impedance range achieves a data rate approximately $15$ times that of the direct channel and a secrecy rate approximately $5$ times higher at $30~\text{dBm}$, while attaining performance comparable to the full impedance range (within 4.2\% for data rate and 0.7\% for secrecy rate). Furthermore, the reduced range yields significant convergence speedups: it converges within $95$ iterations compared to $514$ for the full range---a $5.4$ times reduction---and within $73$ iterations compared to $297$ for the full range---a $4.1$ times reduction. In the \ac{mc} case, both data rate and secrecy rate increase with bandwidth. Across 256~Hz to 30~kHz, the reduced range data rate increases from 1.14 to 54.79~kbps, compared to 0.84 to 40.92~kbps for the full range and 0.053 to 6.69~kbps for the direct channel. Furthermore, the reduced range secrecy rate increases from 0.129 to 10.40~kbps, compared to 0.120 to 8.42~kbps for the full range and 0.027 to 3.33~kbps for the direct channel. Notably, the reduced range outperforms the full range by approximately 34\% in data rate and by 7\%--23\% in secrecy rate---improvements that are larger than those observed in the \ac{sc} case---confirming that the proposed impedance range is beneficial in wideband \ac{mc} deployments. The power split results revealed a fundamental design trade-off: a \ac{uaris}-dominant allocation maximizes data rate, whereas a transmitter-dominant allocation maximizes secrecy rate. These results indicate that the choice of $\mu$ should be guided by the application's performance objective. The system performance under the eavesdropper \ac{csi} error model further revealed that the reduced range consistently outperforms the full range across all uncertainty levels, demonstrating that the reduced range is robust to \ac{csi} errors.
Finally, this paper outlined challenges and future research directions to aid further investigations into \ac{uaris}-assisted underwater networks.
\appendices

\section{Derivation of the Resonant Impedance}
\label{app:derivation_Lvar}
This appendix derives the imaginary component of the resonant impedance, $z_{\text{var}}^0$, denoted by $L_{\text{var}}^{0}$, for the equivalent circuit shown in \cref{fig:equivalent_circuit}. Resonance is defined as the operating point at which the total reactive impedance is zero, resulting in a purely real total impedance. To simplify the analysis and isolate the resonance condition, we assume a lossless circuit and neglect all resistive elements. This assumption is standard for resonance analysis and does not affect the location of the resonant point, which is governed solely by the reactive components~\cite{tianHybridImpedanceMatching2023}.
Rather than working directly with impedances, the derivation proceeds by computing the total admittance of the circuit, since parallel combinations are more conveniently handled in the admittance domain. The analysis begins with the primary-side parallel \ac{lc} branch consisting of the variable inductance $L_{\text{var}}^{0}$ and capacitance $C_0$. The impedance of this parallel combination is given by
\begin{equation}
    Z_p = \frac{sL_{\text{var}}^{0} \cdot \frac{1}{sC_0}}{sL_{\text{var}}^{0} + \frac{1}{sC_0}}
= \frac{sL_{\text{var}}^{0}}{1 + s^2 L_{\text{var}}^{0} C_0},
\end{equation}
where $s=j\omega$. This impedance is transferred to the secondary side through the electromechanical transformer with turns ratio $N_{\text{em}}$, yielding
\begin{equation}
    Z_1 = N_{\text{em}}^2 Z_p
= \frac{N_{\text{em}}^2 sL_{\text{var}}^{0}}{1 + s^2 L_{\text{var}}^{0} C_0}.
\end{equation}

The transferred impedance is in series with the electrical capacitance $C_n^E$, resulting in a combined series impedance
\begin{equation}
    Z_{\text{series}} = Z_1 + \frac{1}{sC_n^E}
= \frac{1 + s^2 L_{\text{var}}^{0}(N_{\text{em}}^2 C_n^E + C_0)}
{sC_n^E(1 + s^2 L_{\text{var}}^{0} C_0)}.
\end{equation}

This series branch is connected in parallel with the equivalent inductance $M_{\text{eq}}$, whose impedance is $Z_L = sM_{\text{eq}}$. Accordingly, the total admittance of the circuit after substituting $s = j\omega$ is
\begin{equation}
    Y_{\text{total}}
= \frac{1}{Z_{\text{series}}} + \frac{1}{Z_L}
= \frac{j\omega C_n^E(1 - \omega^2 L_{\text{var}}^{0} C_0)}
{1 - \omega^2 L_{\text{var}}^{0}(N_{\text{em}}^2 C_n^E + C_0)}
+ \frac{1}{j\omega M_{\text{eq}}}.
\end{equation}

Extracting the imaginary component and enforcing the resonance condition $\text{Im}\{Y_{\text{total}}\}=0$ yields:
\begin{equation}
    \frac{\omega C_n^E(1 - \omega^2 L_{\text{var}}^{0} C_0)}
{1 - \omega^2 L_{\text{var}}^{0}(N_{\text{em}}^2 C_n^E + C_0)}
- \frac{1}{\omega M_{\text{eq}}} = 0.
\end{equation}

Solving for $L_{\text{var}}^{0}$ leads to the closed-form expression:
\begin{equation}
    L_{\text{var}}^{0}
= \frac{1 - \omega^2 C_n^E M_{\text{eq}}}
{\omega^2\left[N_{\text{em}}^2 C_n^E + C_0(1 - \omega^2 C_n^E M_{\text{eq}})\right]}.
\end{equation}

\bibliographystyle{IEEEtran}
\bibliography{references}

\end{document}